\documentclass[conference]{IEEEtran}
\usepackage{xcolor}       
\usepackage{colortbl} 
\usepackage{threeparttable}
\usepackage{multirow}
\usepackage{makecell}
\usepackage{textcomp} 
\usepackage{algorithm}
\usepackage{algorithmicx}
\usepackage{stmaryrd}
\usepackage{algpseudocode} 
\usepackage{amsmath}
\usepackage{amssymb}
\usepackage{makecell}
\usepackage{stackengine}
\usepackage{booktabs}
\usepackage{amsthm}
\newtheorem{definition}{Definition}
\usepackage{cite}
\usepackage[hidelinks]{hyperref}
\usepackage{tikz}
\usetikzlibrary{calc,shapes.geometric, arrows.meta, positioning}
\newtheorem{theorem}{Theorem}
\newtheorem{lemma}[theorem]{Lemma}

\usepackage{marvosym} 
\usepackage{subcaption}
\usepackage{graphicx}       
\usepackage{pgfplots} 
\pgfplotsset{compat=1.16} 

\usepackage{adjustbox}
\definecolor{lightskyblue}{RGB}{173, 216, 230}
\definecolor{offline_black}{RGB}{0,0,0}       
\definecolor{mos_blue}{RGB}{0,102,204}        
\definecolor{our_green}{RGB}{0,153,76}        

\definecolor{aiblue}{HTML}{1f77b4}
\definecolor{aiorange}{HTML}{ff7f0e}
\definecolor{aigreen}{HTML}{2ca02c}
\definecolor{aired}{HTML}{d62728}
\ifCLASSINFOpdf
\else
\fi
\begin{document}
%
\title{Efficient Three-Party Function Secret Sharing for Secure Transformer Inference}

\author{
    \IEEEauthorblockN{
        Yizhen Jiang\textsuperscript{*}, 
        Lin Liu\textsuperscript{*, \Letter}, 
        Zhuotao Liu\textsuperscript{\dag}, 
        RongMao Chen\textsuperscript{*}, 
        Bing Sun\textsuperscript{*}, \\
        Yujie Xue\textsuperscript{*}, 
        YuChuan Luo\textsuperscript{*}, and 
        ShaoJing Fu\textsuperscript{*, \Letter}
    }
    
    \vspace{1ex} 

    \IEEEauthorblockA{
        \textsuperscript{*}National University of Defense Technology, 
        \textsuperscript{\dag}Tsinghua University
    }
    
    \vspace{1ex} 

    \IEEEauthorblockA{
        \textit{\{jiangyizhen, liulin16, chromao, sunbing06, luoyuchuan09, fushaojing\}@nudt.edu.cn,} \\
        \textit{zhuotaoliu@tsinghua.edu.cn, xyj19970628@163.com}
    }
}
	

%


\IEEEoverridecommandlockouts
\makeatletter\def\@IEEEpubidpullup{6.5\baselineskip}\makeatother
\IEEEpubid{\parbox{\columnwidth}{
		Network and Distributed System Security (NDSS) Symposium 2027\\
		22--26 March 2027, Seoul, Republic of Korea\\
		ISBN 978-1-970672-09-1\\  
		https://dx.doi.org/10.14722/ndss.2027.230063\\
		www.ndss-symposium.org
}
\hspace{\columnsep}\makebox[\columnwidth]{}}

\maketitle

\begin{abstract}
  Deploying Large Language Models (LLMs) in regulated domains 
  requires secure inference protocols to prevent the leakage 
  of sensitive prompts and proprietary weights. However, 
  the cryptographic overhead remains prohibitive at the Transformer scale. 
  While Function Secret Sharing (FSS) reduces online costs in 
  two-party computation (2PC), scaling it to 
  three-party computation (3PC) faces
  structural bottlenecks. Existing constructions
  duplicate tree states, lack native Distributed Comparison 
  Functions (DCF) and require costly share conversions for 3PC pipelines. 
  Bypassing these limitations (e.g., Mosformer) triggers severe 
  preprocessing on large models.

  In this paper, we propose an optimized 3PC FSS scheme under the semi-honest
  (3+1) model that preserves the single-traversal tree structure.
  Our design natively supports both Distributed Point Functions
  (DPF) and DCF, and directly outputs additive shares for Replicated Secret Sharing. 
  It yields a 3-round comparison protocol and efficient nonlinear operators for 
  end-to-end Secure Transformer Inference (STI).

  Evaluations on STI workloads (BERT, GPT2, and Llama2-7B) 
  demonstrate superior efficiency against both 2PC and 
  3PC baselines. Compared to the 2PC state-of-the-art, SIGMA, 
  we achieve up to a 2.3$\times$ online speedup. Crucially, 
  on the 7-billion parameter Llama2 model,
  our framework avoids multi-terabyte preprocessing explosions by 
  completing the offline phase 85.2$\times$ faster and 
  reducing offline communication by 193.9$\times$. Within 
  3PC settings, our design resolves severe online-offline 
  performance imbalances observed in prior architectures. 
  Compared to PUMA, which lacks an offline phase, we accelerate 
  online inference by up to 14.4$\times$ and reduce online 
  communication by up to 115$\times$. Conversely, against Mosformer, 
  which relies heavily on preprocessing, we decrease offline 
  runtime by 92.5$\times$, while maintaining comparable 
  online efficiency and inference accuracy.
\end{abstract}


%
\IEEEpeerreviewmaketitle

\section{Introduction}
Large language models (LLMs) have become essential infrastructure across a wide range of 
computing tasks~\cite{mckinsey2024stateai}. 
Currently, state-of-the-art models are typically deployed via cloud APIs~\cite{lmaas2024survey}, 
requiring users to upload prompts and documents to third-party servers. However, in regulated domains, 
this paradigm introduces unacceptable privacy risks. Consider the deployment of a proprietary clinical LLM: 
cloud inference requires 
hospitals to upload sensitive patient records, risking violations of strict privacy regulations 
such as the European Union's 
General Data Protection Regulation (GDPR), in which a single breach can trigger fines of up to 4\% of global annual revenue~\cite{gdpr-fines}.
Conversely, local deployment requires the model owner to release valuable model weights. 

Secure Transformer Inference (STI) resolves this dilemma. 
By leveraging secure multi-party computation (MPC), such 
systems can maintain both inputs and model parameters as secret shares among independent evaluators, 
preventing any single entity from accessing either asset in plaintext. This protection makes STI applicable to 
scenarios where data holders cannot disclose their inputs and model providers 
do not wish to distribute their weights.
While MPC provides these privacy guarantees, it introduces substantial computation
and communication overhead compared to plaintext inference.
The research challenge is therefore to minimize this cryptographic cost
while preserving confidentiality.


\subsection{Function Secret Sharing for STI}
Function Secret Sharing (FSS) \cite{Bolye0,Bolye1} has 
emerged as a lightweight MPC primitive that 
minimizes online costs by shifting heavy cryptographic operations to a preprocessing phase.
Due to this efficiency, 
FSS powers state-of-the-art Privacy-Preserving Machine Learning (PPML)
and STI frameworks \cite{SIGMA, gupta2022llama, wagh2022pika}, with the FSS-based 
SIGMA \cite{SIGMA} significantly outperforming other MPC frameworks \cite{Iron,Mpcformer,Bolt,BumbleBee}  
in 2PC settings. However, 2PC frameworks inherently suffer from communication bottlenecks. 
Specifically, their reliance on Beaver triples \cite{beaver} for basic multiplications 
necessitates frequent interactions and massive online communication overheads during end-to-end inference.

To overcome these bottlenecks, recent STI architectures shift to three-party computation (3PC).
By utilizing Replicated Secret Sharing (RSS) \cite{rss}, 
3PC frameworks reduce the need for Beaver triples, 
dramatically improving online efficiency \cite{puma, ditto, Privformer}.
Naturally, combining FSS with RSS represents a promising path toward industrial-scale STI.
Unfortunately, existing 3PC FSS constructions \cite{zyskind2024high,ORAM,bunn2022cnf,Bolye0} 
fall short in functionality and compatibility. For instance, the construction by 
Zyskind et al.~\cite{zyskind2024high} maintains redundant tree states and outputs 
Shamir shares~\cite{Shamir}, requiring costly conversions before entering an RSS pipeline. 
More critically, it lacks native support for Distributed Comparison Functions (DCF), 
while general multi-party FSS achieves DCF only at a prohibitive $O(2^{n/2})$ complexity~\cite{Bolye0}. 
Mosformer \cite{Mosformer} pioneers 
3PC FSS by rotating two-party evaluations over the full domain, 
but this emulation incurs catastrophic offline overheads. It generates 
213 GB of preprocessing data per output token for 128-token BERT inference under semi-honest settings. 
Since existing semi-honest protocols already impose such prohibitive costs, 
establishing a practical 3PC FSS baseline under semi-honest settings is a strict prerequisite before 
pursuing stronger security models.

\subsection{Contributions}\label{sec:contribution}
To address these limitations, we propose an optimized three-party FSS for STI 
in the semi-honest (3+1) setting, which relies on an offline dealer as is standard in existing 3PC FSS works \cite{zyskind2024high,bunn2022cnf,Bolye0}. 
Our scheme natively supports both Distributed Point Functions (DPF) and DCF via a single Goldreich–Goldwasser–Micali (GGM) tree traversal and 
directly outputs additive shares. Building upon this primitive, 
we construct a suite of efficient nonlinear protocols to accelerate STI. 

Our contributions are summarized as follows:
\begin{itemize}
    \item \textbf{Optimized 3PC FSS Primitives.} We preserve the lightweight characteristics 
    of standard 2PC FSS while expanding it to 3PC. Specifically, for DPF, we add just one auxiliary control 
    bit and one 
    extra correction word per level, and for DCF, we reuse the same traversal and introduce only 
    a comparison state. This fundamentally eliminates the redundant 
    tree evaluations seen in prior 3PC FSS frameworks. Compared to 
    the state-of-the-art by Zyskind et al. \cite{zyskind2024high} (CCS 2024), our protocol accelerates 
    online computation by 2$\times$ and reduces offline overhead by 1.3$\times$ under the semi-honest setting. 

    \item \textbf{Efficient Nonlinear Protocols.} Under semi-honest scenarios, our secure comparison 
    protocol requires only 3 online rounds, yielding a 2.3$\times$ reduction compared to Mosformer. 
    Extending this foundation, we design efficient protocols for nonlinear functions. These designs 
    deliver substantial acceleration over the SOTA Mosformer, achieving offline speedup of up to 101.9$\times$ 
    for Softmax, 30.3$\times$ for GELU, 7.6$\times$ for both Inverse and Reciprocal Square Root, and 
    3.1$\times$ for lookup tables (LUT) evaluations.

    \item \textbf{Practical End-to-End Inference.} We evaluate our framework on BERT, GPT2, and Llama2-7B, 
    demonstrating superior efficiency across both 2PC and 3PC baselines. 
    Against the 2PC SOTA (SIGMA), we achieve up to a 2.3$\times$ online speedup. 
    Crucially, when scaling to Llama2-7B, we avoid the multi-terabyte storage requirements of SIGMA, 
    completing the offline phase 85.2$\times$ 
    faster and reducing offline communication by 193.9$\times$. Within 3PC, we achieve 
    up to a 14.4$\times$ online speedup and a 115$\times$ reduction in online communication compared to PUMA. 
    Furthermore, we eliminate the preprocessing overhead inherent in Mosformer, decreasing offline runtime by 
    92.5$\times$ and communication by 19.4$\times$ for GPT2, while maintaining comparable online efficiency and 
    inference accuracy.

\end{itemize}

\section{RELATED WORK}
\label{sec:relwork}
\subsection{Function Secret Sharing}
Boyle et al.~\cite{Bolye0,Bolye1,Bolye2} introduced 
efficient two-party DPF and DCF, but their general multi-party construction 
is too expensive for PPML. While later three-party schemes reduce this 
cost~\cite{ORAM,bunn2022cnf,zyskind2024high}, they still retain redundant states or omit DCF. 
Our construction instead maps the two-party GGM-tree traversal directly to three parties.
Table~\ref{tab:protocol_performance} compares the resulting asymptotic costs.

\begin{table}[htbp]
  \centering
  \caption{Comparison of three-party FSS protocols with optimal performance highlighted under semi-honest scenarios}
  \label{tab:protocol_performance}
  
  \resizebox{\linewidth}{!}{
    \begin{tabular}{|c|c|c|c|c|c|c|}
      \hline
      \multirow{2}{*}{Protocol} & \multicolumn{3}{c|}{DPF} & \multicolumn{3}{c|}{DCF} \\
      \cline{2-7}
       & Gen & Eval & Key Size & Gen & Eval & Key Size \\
      \hline
      \cite{Bolye0} & $8 \cdot 2^{n/2}$ & $8 \cdot 2^{n/2}$ & $10 \cdot 2^{n/2}$ & $q^3 \cdot 2^{n/2}$ & $q^3 \cdot 2^{n/2}$ & $(q+q^3) \cdot 2^{n/2}$ \\
      \hline
      \cite{ORAM} & $4\sqrt{n}$ & $2\sqrt{n}$ & $3\sqrt{n}$ & --- & --- & --- \\
      \hline
      \cite{bunn2022cnf} & $4\log n$ & $3\log n$ & $12\log^2 n$ & --- & --- & --- \\
      \hline
      \cite{zyskind2024high} & $4\log n$ & $2\log n$ & \cellcolor{lightskyblue}$2\log n$ & --- & --- & --- \\
      \hline
      Ours & \cellcolor{lightskyblue}$3\log n$ & \cellcolor{lightskyblue}$\log n$ & \cellcolor{lightskyblue}$2\log n$ & \cellcolor{lightskyblue}$6\log n$ & \cellcolor{lightskyblue}$2\log n$ & \cellcolor{lightskyblue}$3\log n$ \\
      \hline
    \end{tabular}
  }
  
  \vspace{4pt}
  {\footnotesize \raggedright
  \textbf{Key size} refers to the size of FSS key. \textbf{Gen/Eval} indicates the number of invocations to the pseudorandom generator during generation and evaluation processes, respectively. The symbol `---' indicates the primitive is not supported. $q$ refers to the group size of output. $n$ refers to the input bit length.\par}
\end{table}

\subsection{Privacy-Preserving Machine Learning}
Early studies on PPML focused on convolutional neural networks (CNNs) and recurrent neural networks (RNNs)
\cite{CNN1,CNN2,cnn3,CNN4,RNN1,RNN2,RNN3}. However, with the widespread application of the transformer, 
the demand for STI has increased. Recent STI frameworks generally fall into three paradigms.

\textbf{2PC Frameworks.} STI frameworks first emerged in the 2PC setting. THE-X \cite{THE-X} 
builds an STI framework based on Homomorphic Encryption (HE) but requires plaintext data for 
knowledge distillation (KD), a fine-tuning process used to recover the accuracy drop 
caused by MPC-friendly approximations, which breaks the strict data obliviousness. 
Later frameworks, such as Iron \cite{Iron}, BOLT \cite{Bolt}, and CipherGPT \cite{Ciphergpt}, 
improve accuracy and computational efficiency through function approximation (Func Appr) or lookup 
table (LUT) without KD. However, these frameworks face fundamental bottlenecks in both 
computation and communication. For example, Iron incurs over 100 GB of online communication 
for generating a single token on BERT-base. To mitigate these bottlenecks, BumbleBee \cite{BumbleBee} 
and NEXUS \cite{NEXUS} improve efficiency through ciphertext compression computation or 
low-degree polynomial approximations. 

\textbf{2PC+dealer Frameworks.} To accelerate 2PC protocols, 
several frameworks introduce a trusted third party (TTP) to generate correlated 
randomness during the preprocessing phase. MPCFormer \cite{Mpcformer} and SecFormer 
\cite{Secformer} implement nonlinear functions via MPC-friendly polynomial approximations 
or Fourier approximations and use preprocessed randomness to speed up inference. 
However, they rely on KD to correct accuracy loss. SHAFT \cite{SHAFT} further 
optimizes Softmax and GELU functions through Fourier approximation, 
reducing communication by 25–41$\%$. SIGMA \cite{SIGMA} proposes a hybrid protocol combining FSS and additive 
secret sharing (ASS), utilizing LUT for efficient nonlinear computations without costly online interactions.  
However, offloading the generation of Beaver triples to the dealer incurs large storage and communication overheads.

\textbf{3PC Frameworks.} Another line of work explores STI in the 3PC setting. PUMA \cite{puma} and 
Ditto \cite{ditto} leverage RSS to outperform 2PC frameworks in the semi-honest model. 
Privformer \cite{Privformer} achieves malicious security but requires KD to restore precision, and its 
approximations are restricted to 
vanilla transformers~\cite{attention}, failing to support modern architectures like BERT and GPT. 
Mosformer \cite{Mosformer} supports complex models (e.g., BERT, GPT) without KD in both semi-honest and malicious 
settings. While it achieves a 3--6$\times$ online speedup over PUMA and Ditto in the semi-honest setting, 
this efficiency hinges on an FSS emulation strategy that shifts evaluations offline, 
incurring impractical storage overheads. To resolve this bottleneck, we propose native 3PC FSS primitives, 
delivering a highly efficient and practical semi-honest framework.

\section{Preliminaries}
\subsection{Notations}\label{sec:Notations}
Let $\lambda$ denote the security parameter. 
We use $P_i$ to denote the $i$-th party, where $i \in \{0,1,2\}$. 
Vectors are represented by bold lowercase $\vec{x}$, where $\vec{x}[i]$ 
denotes the $i$-th element of the vector $x$. Similarly, a lowercase 
letter $x^{\ell}$ denotes a variable with $\ell$ bits and $x[i]$ denotes 
the $i$-th bit in the binary representation. We use $\mathbb{Z}_2^l$ to 
denote the ring of integers modulo $2^l$, and $\mathbb{R}$ to denote 
real numbers. 
We use $\text{Convert}_\mathbb{G}: \{0, 1\}^{\lambda} \rightarrow \mathbb{G}$, 
abbreviated as $C_{\mathbb{G}}(\cdot)$, to denote a function that maps a 
random string to a pseudorandom element in $\mathbb{G}$ \cite{Bolye1} 
and $G(\cdot)$ denotes a pseudorandom generator (PRG). $x \leftarrow y$ 
indicates that $x$ is assigned by $y$. $x = y$ indicates that $x$ is 
equal to $y$. $1\{P\}$ denotes the indicator function that is 1 when 
the predicate $P$ is true and 0 when $P$ is false. We instantiate the output space as 
$\mathbb{G}_{\text{out}} = \mathbb{Z}_{2^{\ell_{\text{out}}}}$ and let $\bar{z} \in \{0,\ldots,2^{\ell_{\mathrm{out}}}-1\}$ be the integer value of 
$z \in \mathbb{G}_{\mathrm{out}}$. 

\subsection{Cryptographic Primitives}\label{sec:Cryptographic}
\textbf{Additive Secret Sharing.}\label{sec:Secret Sharing} Our work involves the following two ASS methods, and we describe them with semi-honest security.

$(\setlength{\arraycolsep}{1pt} 
\renewcommand{\arraystretch}{0.5} \begin{array}{c} n \\ n \end{array})$-sharing  
$\llbracket x \rrbracket^n$. A secret value $x$ is $\llbracket \cdot \rrbracket$-shared between $n$ parties and then $P_b$ holds $\llbracket x \rrbracket_b$ such that $\sum_{b=0}^{n-1}\llbracket x \rrbracket_b = x$. 

$(\setlength{\arraycolsep}{1pt} \renewcommand{\arraystretch}{0.5} 
\begin{array}{c} 3 \\ 2 \end{array})$-sharing  
$\langle x \rangle$ (i.e., RSS). A secret value $x$ is $\langle \cdot \rangle$-shared between 
$3$ parties and then $P_b$ holds $\langle x \rangle_b = (\llbracket x \rrbracket_b, 
\llbracket x \rrbracket_{b+1})$ such that $x = \llbracket x \rrbracket_0+\llbracket x 
\rrbracket_1+\llbracket x \rrbracket_2$. RSS satisfies the consistency property. 
Let $(a_0, b_0), (a_1, b_1), (a_2, b_2)$ be the RSS shares held by parties $P_0,P_1,P_2$, 
respectively. The shares are consistent if and only if $a_i = b_{i+2}$ for $i \in Z_3$. 
Furthermore, computations over RSS shares rely on the following protocols, 
which are primarily adapted from ABY3 \cite{mohassel2018aby3}:
\begin{itemize}
    \item $\mathcal{F}_{\text{reshare}}$: Given $(\setlength{\arraycolsep}{1pt} \renewcommand{\arraystretch}{0.5} \begin{array}{c} 3 \\ 3 \end{array})$-shared $\llbracket x \rrbracket$, to obtain $\langle x \rangle$, $P_b$ locally computes: $\llbracket x' \rrbracket_b = \llbracket x \rrbracket_b + \llbracket r \rrbracket_b,$ where the auxiliary parameter $\llbracket r \rrbracket_b$ satisfies $\llbracket r \rrbracket_0 + \llbracket r \rrbracket_1 + \llbracket r \rrbracket_2 = 0$ (generated offline as in \cite{Falcon}). Then $P_b$ sends $\llbracket x' \rrbracket_b$ to $P_{b+1}$ and sets $\langle x_b \rangle \leftarrow \left( \llbracket x' \rrbracket_b, \llbracket x' \rrbracket_{b+1} \right)$.
    \item $\mathcal{F}_{\text{add}}$: Given $(\setlength{\arraycolsep}{1pt} \renewcommand{\arraystretch}{0.5} \begin{array}{c} 3 \\ 2 \end{array})$-shared values $\langle x \rangle$ and $\langle y \rangle$, to obtain $\langle x+y \rangle$, $P_b$ locally computes $\langle x+y \rangle_b \leftarrow (\llbracket x \rrbracket_b + \llbracket y \rrbracket_b, \llbracket x \rrbracket_{b+1} + \llbracket y \rrbracket_{b+1})$. In addition, for a public constant $c$, $\langle x \rangle + c$ can be computed as 
    $(\llbracket x \rrbracket_0 + c, \llbracket x \rrbracket_1, \llbracket x \rrbracket_2 )$, where $P_b$ can locally compute its shares.
    \item $\mathcal{F}_{\text{mul}}$: Given $(\setlength{\arraycolsep}{1pt} \renewcommand{\arraystretch}{0.5} \begin{array}{c} 3 \\ 2 \end{array})$-shared values $\langle x \rangle$ and $\langle y \rangle$, to obtain $\langle xy \rangle$,
    $\llbracket z \rrbracket_b = \llbracket x \rrbracket_b \llbracket y \rrbracket_b + \llbracket x \rrbracket_{b+1} \llbracket y \rrbracket_b + \llbracket x \rrbracket_b \llbracket y \rrbracket_{b+1}$, where $z = \llbracket z \rrbracket_0 + \llbracket z \rrbracket_1 + \llbracket z \rrbracket_2 = xy$. Then parties invoke $\mathcal{F}_{\text{reshare}}(\llbracket z \rrbracket)$ to get the final share $\langle z \rangle = \langle xy \rangle$. In addition, for a public constant $c$, $\langle x \rangle \cdot c$ can be computed as 
    $(\llbracket x \rrbracket_0 \cdot c, \llbracket x \rrbracket_1 \cdot c, \llbracket x \rrbracket_2 \cdot c)$, where $P_b$ can locally compute its shares.
    \item $\mathcal{F}_{\text{open}}$: Given $(\setlength{\arraycolsep}{1pt} \renewcommand{\arraystretch}{0.5} \begin{array}{c} 3 \\ 2 \end{array})$-shared values $\langle x \rangle$, to obtain $x$, $P_b$ sends $\llbracket x \rrbracket_b$ to $P_{b+1}$, then $P_b$ can locally compute $x = \llbracket x \rrbracket_0 + \llbracket x \rrbracket_1 + \llbracket x \rrbracket_2$.
    \item $\mathcal{F}_{\text{trunc}}$: Given $(\setlength{\arraycolsep}{1pt} \renewcommand{\arraystretch}{0.5} \begin{array}{c} 3 \\ 2 \end{array})$-shared $\langle x \rangle$ and a number $f$, share $\left\langle x / 2^f \right\rangle$ between the parties.
    \item $\mathcal{F}_{\text{B2A}}$: Given  $(\setlength{\arraycolsep}{1pt} \renewcommand{\arraystretch}{0.5} \begin{array}{c} 3 \\ 2 \end{array})$-shared boolean-sharing $\langle x \rangle$, convert $\langle x \rangle$ to arithmetic-sharing $\left\langle x'  \right\rangle$.
\end{itemize}

\textbf{Function Secret Sharing \cite{Bolye0, Bolye1}.}\label{sec:fss} For a function family $\mathcal{F}$, a function $f \in \mathcal{F}$ is split into two additive shares $f_0$ and $f_1$, such that for any $x$ in the domain of $f$, $f_0(x) + f_1(x) = f(x)$. For $b \in \{0,1\}$, a single share $f_b$ does not reveal any information about $f$. The formal definition of FSS is as follows.

\textbf{Definition 1} (Function Secret Sharing). Given the domain $\mathbb{G}_{in}$ and range $\mathbb{G}_{out}$, a (two-party) function secret sharing (FSS) scheme is a pair of probabilistic polynomial-time (PPT) algorithms (Gen, Eval) that satisfy:
\begin{itemize}
    \item $\text{Gen}(1^{\lambda},f)$: Given a security parameter $\lambda$ and a function $f \in \mathcal{F}$, the key generation algorithm generates two short keys $k_0, k_1$ that represent $f_0, f_1$, respectively, without revealing $f$.
    \item $\text{Eval}(b, k_b, x)$: Given the party index $b \in \{0, 1\}$, key $k_b$, and input $x \in \mathbb{G}_{in}$, the evaluation algorithm returns the additive share $f_b(x)$ such that $f_0(x) + f_1(x) = f(x)$.
\end{itemize}

\textbf{Distributed Point Function (DPF) \cite{Bolye1}.}  For $\alpha \in \mathbb{G}_{in}$ and $\beta \in \mathbb{G}_{out}$, the point function $f_{\alpha,\beta}$ is defined as $f_{\alpha,\beta}(\alpha) = \beta$, and $f_{\alpha,\beta}(x) = 0$ when $x \neq \alpha$. The two-party FSS construction of DPF has the following properties.

\textit{DPF Invariance.} Generation and evaluation of the FSS key are based on the GGM tree, where the nodes of the tree consist of a random label $s$ and a control bit $t$. The invariant property of DPF is that only the nodes along the $\alpha$ path have different labels with a control bit of 1, while the nodes on all other paths have identical labels with a control bit of 0.

\textit{Correction Words.} In the GGM tree, $s$ and $t$ are generated pseudo-randomly. To adhere to the DPF invariance, the dealer generates correction words for each layer along the $\alpha$ path to transform the random GGM-style tree. 

\textbf{Distributed Comparison Function (DCF) \cite{Bolye2}.}  For $\alpha \in \mathbb{G}_{in}$ and $\beta \in \mathbb{G}_{out}$, the comparison function $f_{\alpha,\beta}$ is defined as $f_{\alpha,\beta}(x) = \beta$ for $x < \alpha$, and $f_{\alpha,\beta}(x) = 0$ for $x \geq \alpha$. DCF extends the DPF scheme by introducing (i) a state variable $v$ at tree nodes and (ii) a variable correction word ($V_{CW}$) in the correction words. The detailed protocols will be presented in Section \ref{sec:DCF}.

\subsection{Transformer}\label{sec:Transformer}
In each Transformer layer, self-attention maps query $Q$, key $K$, and value $V$ via $\mathrm{Attention}(Q, K, V) = \mathrm{Softmax}(QK^T/\sqrt{d_{\text{model}}} + M)V$, where the mask $M$ is $\mathbf{0}$ for bidirectional models or upper-triangular with $-\infty$ for causal models. 
A feed-forward network (FFN) then computes $\mathrm{FFN}(X) = \mathrm{GELU}(XW_1 + b_1)W_2 + b_2$, and layer normalization (LayerNorm) computes $\mathrm{LayerNorm}(x) = \gamma (x - \mu) / \sigma + \beta$ with mean $\mu$, standard deviation $\sigma$, and learnable parameters $\gamma, \beta$.
\subsection{System Overview}\label{sec:system-overview}
In secure inference, the model owner provides a pre-trained model $\mathbf{M}$, 
and the client provides private input $x$, with the goal of computing $y = \mathbf{M}(x)$. 
Building upon previous works \cite{puma, ditto, Mosformer}, 
we propose a secure $(3 + 1)$ outsourced model, where a 3PC system $P = \{P_0, P_1, P_2\}$ 
executes the inference, and a dealer $D$ \cite{SIGMA, Mpcformer, Secformer}
 only distributes randomness in the offline phase. For inference, the client first splits the input into $\langle x \rangle$ and distributes it to $P$, while the model owner secretly shares the parameters $\langle \theta \rangle$ with $P$ similarly. The dealer also distributes input-independent randomness to $P$. Then, $P$ collaboratively executes the protocol to compute $\langle y \rangle$ and returns it to the client for reconstruction. 

\textbf{Security and Deployment Model.} Our model in this 
paper is the semi-honest $(3+1)$ model \cite{Bolye0,bunn2022cnf}. 
We consider a static semi-honest adversary that corrupts at most one
online party $P_b$. A corrupted party follows the protocol
but observes its local state and intermediate values. The dealer $D$ is offline, 
non-colluding, and follows the preprocessing protocol. 

Non-collusion relies on institutional diversity and 
economic deterrence. The three evaluators may 
be operated by mutually distrusting entities with 
conflicting interests, such as cloud providers, 
independent auditors, and user consortia. Each evaluator 
earns recurring compute fees without 
taking custody of plaintext assets, whereas collusion would jeopardize this revenue and
expose the participating entities to legal and reputational costs.
The dealer 
need not be an abstract trusted party. It can 
be a regulated non-profit trust authority that 
earns a preprocessing service
fee for distributing input-independent correlated randomness during
initialization, and it never accesses user data.
This model targets regulated industries such as 
healthcare and finance, in which contractual separation 
is enforced through compliance certification and legal 
controls.

\section{Efficient Three-Party FSS} \label{sec:method}
This section presents our three-party FSS 
construction under the semi-honest setting. 
Our construction is a conceptual departure from prior FSS rather than a
re-engineering of it. Its foundation is a role-invariant $(t,u)$ control
state that absorbs the three-party asymmetry into the control logic
instead of the tree structure, enabling a single native traversal for
both DPF and DCF, while existing 3PC designs duplicate tree states. 
Building on this
primitive, our engineering refinements emit additive shares directly and remove the
costly conversion.

\subsection{Three-Party DPF}\label{sec:DPF}
DPF, as a fundamental FSS primitive, is widely used 
in nonlinear protocols. The evaluation traverses a 
GGM tree with two invariants: $(\text{i})$ all off-path 
nodes evaluate to identical values, and $(\text{ii})$ the on-path 
nodes reconstruct payload $\beta$ 
at the target index $\alpha$. In 
standard 2PC GGM trees, 
preserving this invariant is structurally symmetric because two 
parties naturally mirror each other via a single control bit 
and one correction word (CW). However, scaling this architecture to a 
three-party setting fundamentally breaks this symmetry. With three 
independent parties, this pairwise cancellation dynamic 
collapses, causing evaluation paths to diverge asymmetrically. 
Consequently, existing works that attempt direct 3PC extensions are 
forced into severe architectural compromises, either by duplicating 
tree states across parties or by introducing prohibitive per-level 
correction overheads.

To bridge this gap without sacrificing FSS efficiency, 
our core insight is to absorb this asymmetry  
into control logic rather than tree structure. 
Since a single control bit $t$ is insufficient, we introduce 
an auxiliary control bit $u$. This composite state  
$(t, u)$ maps each party to one of three roles at any level. 
Specifically, we anchor one on-path party 
requiring no correction and define the remaining two relative 
to it.

\begin{algorithm}[!t]
  \caption{Three-Party DPF Key Generation ($\text{Gen}^{\ell_{\text{in}}, \ell_{\text{out}}}_{DPF}$)}
  \label{alg:DPF_Gen}
  \makecell[l]{\textbf{Input:}{ The dealer input path $\alpha^{\ell_{\text{in}}}$ and payload $\beta^{\ell_{\text{out}}} \in \mathbb{Z}_{2^{\ell_{\text{out}}}}$.}}\\
  \makecell[l]{\textbf{Output:} The dealer output $(\setlength{\arraycolsep}{1pt} \renewcommand{\arraystretch}{0.5} \begin{array}{c} 3 \\ 3 \end{array})$-shared DPF keys}
  \begin{algorithmic}[1] 
    \State Sample $s_0^{(0)} \leftarrow \{0,1\}^\lambda$, $s_1^{(0)} \leftarrow \{0,1\}^\lambda$ and $s_2^{(0)} \leftarrow \{0,1\}^\lambda$.
    \State Let $t_0^{(0)} = 1$, $t_1^{(0)} = 0$ and $t_2^{(0)} = 1$.
    \State Let $u_0^{(0)} = 1$, $u_1^{(0)} = 0$ and $u_2^{(0)} = 0$.
    \For{$i = 1$ to $n$}
        \If{$\alpha[i] = 0$} $\text{Keep} \leftarrow L$, $\text{Lose} \leftarrow R$.
        \Else \ $\text{Keep} \leftarrow R$, $\text{Lose} \leftarrow L$.
        \EndIf
        \For{$j = 0$ to $2$}
        \State $s_j^L \| t_j^L \| u_j^L\| s_j^R \| t_j^R\| u_j^R \leftarrow G(s_{j}^{(i-1)})$.
        \If{$(t^{(i-1)}_{j} = 0$ and $u^{(i-1)}_{j} = 0)$} $ZId \leftarrow j $. 
        \ElsIf{$(t^{(i-1)}_{j} = 1$ and $u^{(i-1)}_{j} = 0)$} $OId \leftarrow j$
        \Else \ $BId \leftarrow j$ 
        \EndIf
        \State $u_{j}^L \leftarrow 0$ if $t_{j}^L = 0$ and $u_{j}^R \leftarrow 0$ if $t_{j}^R = 0$.
        \EndFor
        \State $s_{CW_{1}} \leftarrow s_{ZId}^{\text{Lose}} \oplus s_{OId}^{\text{Lose}}, $ $t_{CW_{1}}^L \leftarrow t_{ZId}^L \oplus t_{OId}^L \oplus \alpha[i] \oplus 1,$ $t_{CW_{1}}^R \leftarrow t_{ZId}^R \oplus t_{OId}^R \oplus \alpha[i],$ $u_{CW_{1}}^L \leftarrow u_{ZId}^L \oplus u_{OId}^L \oplus \alpha[i] \oplus 1$ and $u_{CW_{1}}^R \leftarrow u_{ZId}^R \oplus u_{OId}^R \oplus \alpha[i]$. 
        \State $s_{CW_{2}} \leftarrow s_{ZId}^{\text{Lose}} \oplus s_{BId}^{\text{Lose}},$ $t_{CW_{2}}^L \leftarrow t_{ZId}^L \oplus t_{BId}^L \oplus \alpha[i] \oplus 1,$  $t_{CW_{2}}^R \leftarrow t_{ZId}^R \oplus t_{BId}^R \oplus \alpha[i],$ $u_{CW_{2}}^L \leftarrow u_{ZId}^L \oplus u_{BId}^L \oplus \alpha[i] \oplus 1$ and $u_{CW_{2}}^R \leftarrow u_{ZId}^R \oplus u_{BId}^R \oplus \alpha[i]$. 
        \If {$t_{ZId}^{\text{Keep}} = 1$}
            \State $Rand \stackrel{\$}{\leftarrow} [1, 2], Idx \leftarrow$ $[OId, BId][Rand-1]$ .
            \State $t_{CW_{Rand}}^{\text{Keep}} = t_{Idx}^{\text{Keep}} \oplus 1$.
            \If {$u_{ZId}^{\text{Keep}} = 0$ and $Rand = 1$} $u_{CW_{2}}^{\text{Keep}} = u_{BId}^{\text{Keep}}$.
            \Else \ $u_{CW_{1}}^{\text{Keep}} = u_{OId}^{\text{Keep}}$.
            \EndIf
        \Else \  $u_{CW_{2}}^{\text{Keep}} = u_{BId}^{\text{Keep}}$.
        \EndIf
        \State ${CW}^{(i)} \leftarrow s_{CW_{1}} \| t_{CW_{1}}^L \| t_{CW_{1}}^R \| u_{CW_{1}}^L \| u_{CW_{1}}^R \| s_{CW_{2}}\|  $
\Statex \hspace{2em} $t_{CW_{2}}^L \| t_{CW_{2}}^R \| u_{CW_{2}}^L \| u_{CW_{2}}^R$.
        \State $s_b^{(i)} \leftarrow s_b^{\text{Keep}} \oplus \left[(t_b^{(i-1)} \oplus u_b^{(i-1)}) \cdot s_{CW_{1}}\right] \oplus \left[(t_b^{(i-1)} \cdot u_b^{(i-1)}) \cdot s_{CW_{2}}\right]$ for $b \in [0, 2]$.
        \State $t_b^{(i)} \leftarrow t_b^{\text{Keep}} \oplus t_b^{(i-1)} \cdot t_{CW}^{\text{Keep}}, u_b^{(i)} \leftarrow u_b^{\text{Keep}} \oplus u_b^{(i-1)} \cdot u_{CW}^{\text{Keep}}$ 
    \EndFor
    \If {$t_1^{(n)} = 1$}
        \State $CW^{(n+1)} \leftarrow \text{C}_{\mathbb{G}}(s_0^{(n)}) + \text{C}_{\mathbb{G}}(s_2^{(n)}) - 2 \cdot \text{C}_{\mathbb{G}}(s_1^{(n)}) - 2 \cdot \beta$.
    \Else
      \State $CW^{(n+1)} \leftarrow \beta + \text{C}_{\mathbb{G}}(s_1^{(n)})  - \mathsf{Post}(\text{C}_{\mathbb{G}}(s_0^{(n)})) - \mathsf{Post}(\text{C}_{\mathbb{G}}(s_2^{(n)}))$.
    \EndIf
    \State Let $k_b = s_b^{(0)}  \|CW^{(1)} \| \cdots \| CW^{(n+1)}$ for $b \in [0, 2]$
    \State \textbf{return} $(k_0, k_1,k_2)$
  \end{algorithmic}
\end{algorithm}

\begin{figure}[htbp]
    \centering
    \includegraphics[width=0.48\textwidth]{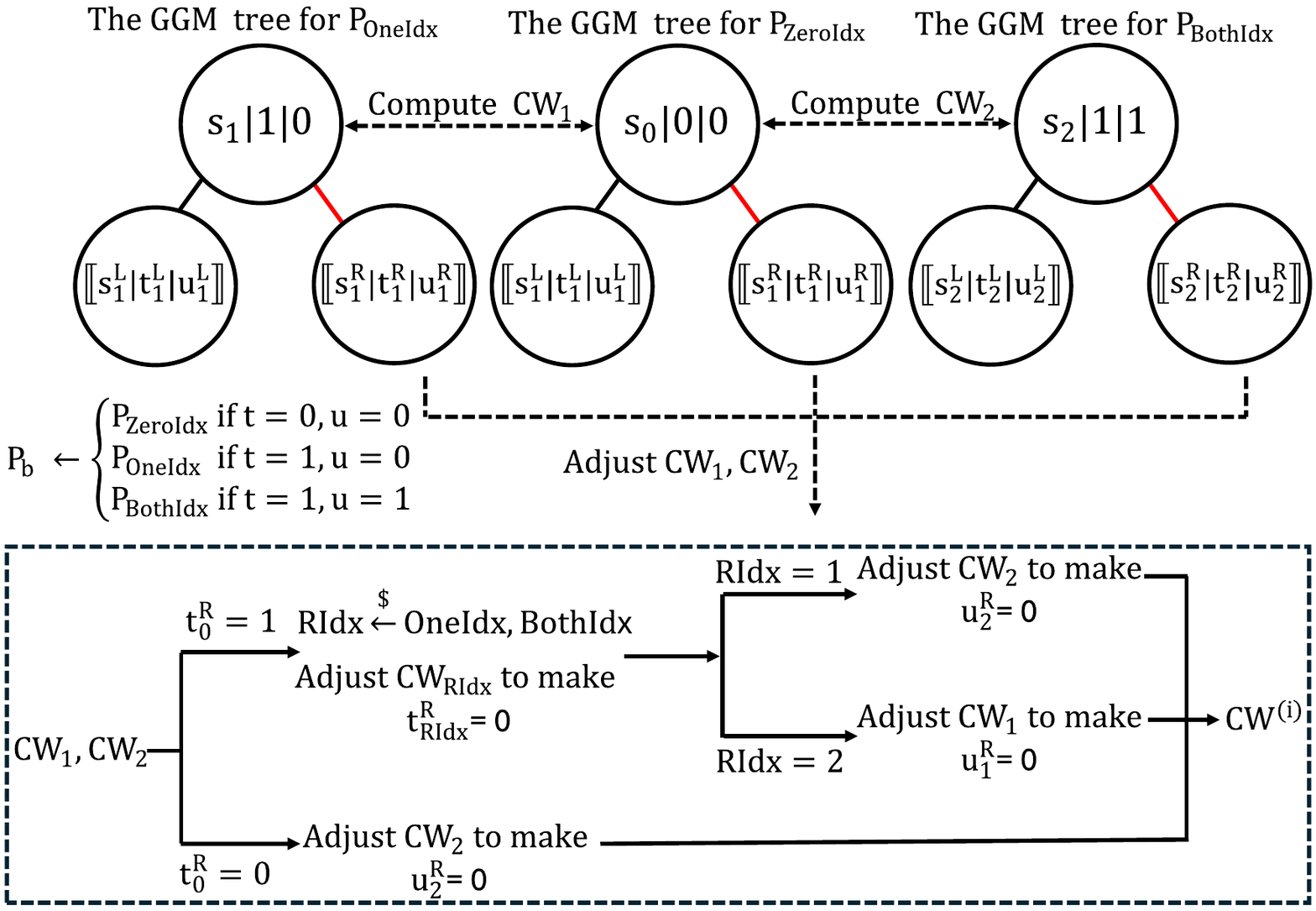} 
  \caption{\textbf{The $i$-th ($i<n$) Layer of correction word generation of three-party DPF}}
  \label{3DPF1}
\end{figure}

Figure \ref{3DPF1} illustrates our intuition 
of maintaining one reference path and two relative 
corrections, in which the red line indicates the target 
path $\alpha$. At each non-leaf level, one party serves as the 
anchor where the keep-child already lies on the correct target 
branch. The other two parties align to this anchor through $CW_1$ 
and $CW_2$. The control state $(t,u)$ records the active role for 
each party, enabling the algorithm to safely maintain a single tree 
state using local correction words. This perspective separates our 
design from previous FSS constructions \cite{zyskind2024high}. 
The protocol in \cite{zyskind2024high} explicitly maintains 
additional tree states and converts the final outputs into Shamir 
shares. Conversely, our construction preserves the single-traversal 
structure and confines the three-party asymmetry to compact control logic.

Based on this insight, 
Algorithm \ref{alg:DPF_Gen} formalizes 
our key generation protocol into three stages: 
root initialization (Lines 1–3), level-by-level 
invariant maintenance (Lines 4–29), and final-layer 
payload reconstruction (Lines 30–34). For readability, 
we write $n = \ell_{\text{in}}$ in 
Algorithms \ref{alg:DPF_Gen}--\ref{alg:DCF_Eval}.

\begin{equation}
  \label{eq:constraints} 
  \begin{aligned} 
    &\neg(t_0 \oplus t_1 \oplus t_2) \land (t_0 \lor t_1 \lor t_2) = 1, \\
    &u_0 \oplus u_1 \oplus u_2 = 1 \\
  \end{aligned}
\end{equation}

At any intermediate level $i<n$ (Lines 4–29), 
the primary challenge is to strictly preserve 
the DPF invariant. In three-party settings, we 
define this as follows: on the target 
path $\alpha$, the parties must maintain different 
seeds $s$ and constrained control states $(t,u)$ 
(illustrated by Equation \ref{eq:constraints}, and 
when $t=0$, $u$ is forced to $0$). Conversely, once 
diverging from $\alpha$, all parties must have identical 
seeds and control bits. While constraints on control
bits seemingly risk privacy, each party holds only a single
local $(t,u)$ state, which is consistent with either
branch. 

To maintain this invariant, the control 
states $(t, u)$ dynamically map each party to a 
specific role: \textsf{ZId} (the anchored party on the 
target path $\alpha$ where $(t,u)=(0,0)$), \textsf{OId}
(the party requiring $CW_1$ where $(t,u)=(1,0)$), 
and \textsf{BId} (the party requiring $CW_2$ where $(t,u)=(1,1)$). 
Following standard conventions \cite{Bolye1}, correction is 
activated when the primary control bit $t = 1$. 
The auxiliary bit $u$ then acts as a multiplexer: $u=0$ 
activates $CW_1$, and $u=1$ activates $CW_2$. 

This role classification directly dictates the 
correction logic. For the deviating path (Lose child), 
the dealer computes $CW_1$ and $CW_2$ (Lines 10–17) to align 
the deviating parties with the \textsf{ZId}. Intuitively, this 
step acts as two independent 2PC FSS corrections relative to a 
shared anchor, guaranteeing identical subsequent off-path traversals. 
For the target path (Keep child), 
the dealer adjusts the keep-child bits (Lines 18–28) to sustain 
the invariant for the next level. This ensures 
exactly one party assumes the anchor role (forced to $t=0, u=0$) 
while the others correctly inherit the active correction flags, 
preserving the 3PC invariant without duplicating 
the tree state.
 
At the leaf level ($i=n$) (Lines 30–34), the final task 
is payload reconstruction. The DPF invariant requires the three 
values on every non-target path to be identical. Let
$x_b=\mathrm{C}_{\mathbb{G}}(s_b^{(n)})$. For a non-target input,
$x_0=x_1=x_2=x$. We therefore adopt an asymmetric reconstruction that 
guarantees a zero output on non-target paths: $\frac{x_0}{2}-x_1+\frac{x_2}{2}$.

Since division by two is undefined in the output ring, we perform
the arithmetic used by $\mathsf{Post}$ in a one-bit extension of that
ring. Let $M=2^{\ell_{\mathrm{out}}}$
and
$Q=2M=2^{\ell_{\mathrm{out}}+1}$.
Elements of $\mathbb Z_M$ are identified with their canonical
representatives in $\mathbb Z_Q$. All scalar correction words and
corrected local values supplied to $\mathsf{Post}$ are computed
modulo $Q$, while the resulting shares are reduced modulo $M$.
The algorithms
omit these embeddings and reductions for readability.

For $z\in\mathbb Z_Q$, let
$\bar z\in\{0,\ldots,Q-1\}$ be its canonical representative and
define
\[
\pi(z)=z\bmod M,\quad
\operatorname{Half}_M(z)
=
\left\lfloor\frac{\bar z}{2}\right\rfloor,
\quad
\operatorname{bit}(z)=\bar z\bmod2.
\]
For a selector $\rho\in\{0,1\}$, define
\begin{equation}
\label{eq:post-definition}
\begin{aligned}
\mathsf{Post}_0(z;\rho)
&=
\operatorname{Half}_M(z)
+(1-\rho)\operatorname{bit}(z),\\
\mathsf{Post}_2(z;\rho)
&=
\operatorname{Half}_M(z)
+\rho\operatorname{bit}(z).
\end{aligned}
\end{equation}
Both outputs are taken modulo $M$. When $\rho=0$, $P_0$ rounds
upward and $P_2$ rounds downward. When $\rho=1$, the two parties
exchange their rounding roles.

Key generation uses the fixed selector $\rho=0$. During evaluation,
let $c=CW^{(n+1)}$, let
$z_b=x_b+t_b^{(n)}c$ in $\mathbb Z_Q$, and set
$\rho=\operatorname{bit}(c)$. For $b\in\{0,2\}$, the notation
$\mathsf{Post}(z_b)$ in Algorithm~\ref{alg:DPF_Eval} therefore means
$\mathsf{Post}_b(z_b;\rho)$.

For a non-target input, the DPF invariant gives
$z_0=z_1=z_2=z$. Complementary rounding then yields
\begin{equation}
\label{eq:post-complement}
\mathsf{Post}_0(z;\rho)-\pi(z)+\mathsf{Post}_2(z;\rho)
\equiv0\pmod M.
\end{equation}

On the target path, the terminal control bits follow one of three
patterns: $(t_0^{(n)},t_1^{(n)},t_2^{(n)})
\in\{(1,1,0),(0,1,1),(1,0,1)\}$.

For the first two patterns, the correction word satisfies
$c\equiv x_0+x_2-2x_1-2\beta\pmod Q$.
The two arguments supplied to $\mathsf{Post}_0$ and
$\mathsf{Post}_2$ have the same parity. Modular halving therefore
gives
\[
\begin{aligned}
&\mathsf{Post}_0(x_0+t_0^{(n)}c;\rho)
-\pi(x_1+c)
+\mathsf{Post}_2(x_2+t_2^{(n)}c;\rho)\\
&\qquad\equiv
\operatorname{Half}_M(x_0+x_2+c)-\pi(x_1+c)\\
&\qquad\equiv\beta\pmod M.
\end{aligned}
\]

For $(t_0^{(n)},t_1^{(n)},t_2^{(n)})=(1,0,1)$, let
$h_0=\mathsf{Post}_0(x_0;0),
h_2=\mathsf{Post}_2(x_2;0)$,
and define
$c\equiv\beta+x_1-h_0-h_2\pmod Q$.
The correction-translation identity gives
\[
\begin{aligned}
&\mathsf{Post}_0(x_0+c;\rho)-\pi(x_1)
+\mathsf{Post}_2(x_2+c;\rho)\\
&\qquad\equiv
h_0+h_2+\pi(c)-\pi(x_1)
\equiv\beta\pmod M.
\end{aligned}
\]
Thus, reconstruction is exact in $\mathbb Z_M$ on both target and
non-target paths. Equation~\ref{eq:final} summarizes the local output rule and 
the formal
proof is provided in Appendix~\ref{appendix:Post}. 
\begin{equation}
\label{eq:final}
\llbracket res \rrbracket_b=
\begin{cases}
-\pi(z_1), & b=1,\\
\mathsf{Post}_b(z_b;\rho), & b\in\{0,2\}.
\end{cases}
\end{equation}

\begin{figure}[htbp]
  \centering
  \includegraphics[width=\columnwidth]{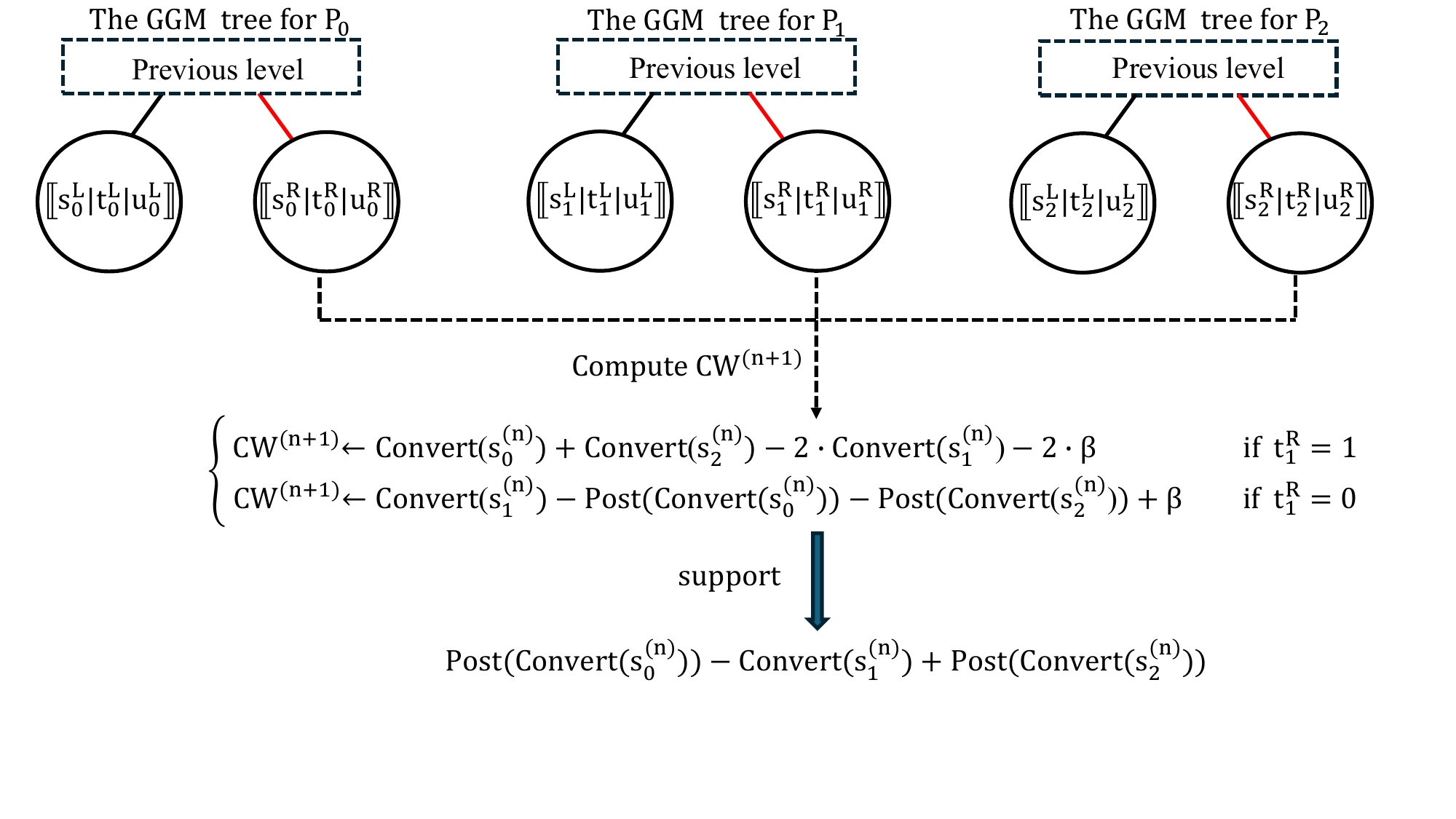} 
  
  \vspace{-0.6cm} 
  
  \caption{\textbf{The final Layer of correction word generation of three-party DPF}} 
  \label{3DPF2}
\end{figure}

\begin{algorithm}[h]
  \caption{Three-Party DPF Evaluation ($\text{Eval}^{\ell_{\text{in}}, \ell_{\text{out}}}_{DPF}$)}
  \label{alg:DPF_Eval}
  \makecell[l]{\textbf{Input: }{$P_b$ inputs $(\setlength{\arraycolsep}{1pt} \renewcommand{\arraystretch}{0.5} 
\begin{array}{c} 3 \\ 3 \end{array})$-shared DPF key $k_b$ and $x^{n}$.}}\\
  \makecell[l]{\textbf{Output: }{$P_b$ outputs $(\setlength{\arraycolsep}{1pt} \renewcommand{\arraystretch}{0.5} 
\begin{array}{c} 3 \\ 3 \end{array})$-shared $\llbracket res \rrbracket$, where $res = \text{Eval}(x)$ }}\
  \begin{algorithmic}[1] 
    \State Parse $k_b = s_b^{(0)}  \| CW^{(1)} \| \cdots \| CW^{(n+1)}$ and let $t^{(0)} = 1$ if $b \neq 1$ and let $u^{(0)} = 1$ if $b = 0$.
    \For{ $i = 1$ to $n$}
    \State Parse $CW^{(i)} = s_{CW_{1}} \| t_{CW_{1}}^L \| t_{CW_{1}}^R \| u_{CW_{1}}^L \| u_{CW_{1}}^R\| $
\Statex \hspace{2em} $s_{CW_{2}} \| t_{CW_{2}}^L$ $\| t_{CW_{2}}^R \| u_{CW_{2}}^L \| u_{CW_{2}}^R$.
    \State Let $W_j = (s_{CW_j} \| t^L_{CW_j} \| u^L_{CW_j} \| s^R_{CW_j} \| t^R_{CW_j} \| u^R_{CW_j})$
    \State $\tau^{(i)}_{b} \leftarrow G(s_{b}^{(i-1)}) \oplus \left[(t^{i-1}_b \oplus u^{i-1}_b) \cdot W_1 \right] \oplus \left[(t^{i-1}_b \cdot u^{i-1}_b) \cdot W_2 \right]$
    \State Parse $\tau^{(i)}_{b} = s^L \| t^L \| u^L\|  s^R \| t^R \| u^R \in \{0, 1\} ^ {2(\lambda+2)}$
    \If{$x_{i} = 0$}  $s^{(i)} \leftarrow s^{L}$, $t^{(i)} \leftarrow t^{L}$, $u^{(i)} \leftarrow u^{L}$.
    \Else \ $s^{(i)} \leftarrow s^{R}$, $t^{(i)} \leftarrow t^{R}$, $u^{(i)} \leftarrow u^{R}$.
    \EndIf
    \EndFor
\If{$b = 1$} $\llbracket res \rrbracket_b = (-1) \cdot \big[ \mathrm{C}_{\mathbb{G}}(s^{(n)}) + t^{(n)} \cdot CW^{(n+1)} \big]$.
    \Else \ $\llbracket res \rrbracket_b = \mathsf{Post}\left( \text{C}_{\mathbb{G}}(s^{(n)}) + t^{(n)} \cdot CW^{(n+1)} \right)$.
    \EndIf
    \State \textbf{return} $\llbracket res \rrbracket_b$ 
  \end{algorithmic}
\end{algorithm}

In the online phase, Algorithm \ref{alg:DPF_Eval} performs one GGM-tree traversal 
on public input $x$ with a local lookup of the $(t,u)$ state 
to determine the active correction 
(none, $CW_1$, or $CW_2$). It completely avoids multi-path branching 
and eliminates expensive additive 
share conversions. The protocol directly outputs additive
shares satisfying 
$\llbracket res \rrbracket_0 +\llbracket res \rrbracket_1 + \llbracket res\rrbracket_2 = f_{\alpha,\beta}(x)$.

\textbf{DPF Complexity.} Suppose that the input length 
is $n$, $\lambda$ is the security parameter, and $\ell$ is the length 
of the output payload $\beta$. The key size of the three-party DPF 
is $n(2 \lambda + 4) + \lambda + \ell + 1$ bits. Its online phase preserves the same single GGM traversal as standard 2PC DPF and requires $n$ calls of PRG. Correctness and security proofs are detailed in Appendices \ref{appendix:correctness} and \ref{appendix:security}, respectively.

\subsection{Three-Party DCF}\label{sec:DCF}
DCF extends DPF from a point function to a prefix comparison function. The transition from DPF to DCF introduces a critical structural challenge: Instead of reconstructing the payload $\beta$ at the final leaf, DCF must continuously evaluate the first divergence between the input $x$ and the target path $\alpha$ at every level. 

We first review the standard 2PC DCF to build intuition. The 2PC protocol augments the tree with a scalar correction word $V_{CW}$ and maintains a carried state $V_\alpha$ to explicitly track the accumulated value on the target path. As formalized in Equation \ref{dcf:cw}, the dealer computes $V_{CW}$ to actively subtract the previous target-path residue via the $-V_\alpha$ term and inject the new comparison contribution via the Lose branch term. Specifically, $\alpha[i] \cdot \beta$ is added since $x < \alpha$ occurs exactly when $\alpha[i]=1$ and $x[i]=0$. During the online phase, party $P_b$ ($b \in \{0, 1\}$) accumulates the local node value into a running state $V$ to maintain the comparison invariant (Equation \ref{dcf:eval}).

\vspace{-1em}

\begin{equation}
  \label{dcf:cw} 
  \begin{aligned}
    V_{CW} &\leftarrow (-1)^{t_1^{(i-1)}} \cdot \big( \text{C}_\mathbb{G} \footnotemark  (v_1^{\text{Lose}} ) - \text{C}_\mathbb{G}(v_0^{\text{Lose}}) \\
    &\quad - V_{\alpha} + \alpha[i] \cdot \beta \big), \\
    V_{\alpha} &\leftarrow V_{\alpha} - \text{C}_\mathbb{G}(v_1^{\text{Keep}}) + \text{C}_\mathbb{G}(v_0^{\text{Keep}}) + (-1)^{t_1^{(i-1)}} \cdot V_{CW}, \\
    &= \text{C}_\mathbb{G}(v_0^{\text{Keep}}) - \text{C}_\mathbb{G}(v_0^{\text{Lose}}) \\
    &\quad - \text{C}_\mathbb{G}(v_1^{\text{Keep}}) + \text{C}_\mathbb{G}(v_1^{\text{Lose}}) + \alpha[i] \cdot \beta
  \end{aligned}
\end{equation}
\footnotetext[1]{Lose refers to the $\bar{\alpha}$ paths in the tree and Keep is the opposite.}

\vspace{-2em}
\begin{equation}
  \label{dcf:eval} 
  \begin{aligned}
    V \leftarrow V + (-1)^{b} \cdot \left[ \text{C}_{\mathbb{G}}(v_b) + t^{i-1}_b \cdot V_{CW} \right]
  \end{aligned}
\end{equation}

Directly adapting this 2PC logic to the 3PC setting fails due to structural asymmetry. 
In standard 2PC, the alternating multiplier $(-1)^b$ symmetrically partitions the two parties, 
perfectly cancelling out off-path evaluation residues. However, extending this binary 
mechanism to 3PC creates a mathematical impossibility. By definition, the FSS invariant 
dictates that all three parties hold identical node values ($v_0 = v_1 = v_2 = v$) and inherited 
control bits ($t_0 = t_1 = t_2 = t$) on any off-path path. Because the sum of the alternating multipliers 
$\sum_{b=0}^{2} (-1)^b$ evaluates to $1$ rather than $0$, applying the traditional update 
rule (Equation \ref{dcf:eval}) yields an uncancelled residue $\Delta$:

\vspace{-1em}
\begin{equation}
\label{eq:naive_residue}
\Delta = \sum_{b=0}^{2} (-1)^b \cdot \left[ \text{C}_{\mathbb{G}}(v) + t_b \cdot V_{CW} \right] = \text{C}_{\mathbb{G}}(v) + t \cdot V_{CW} \neq 0
\end{equation}

This uncancelled residue inevitably propagates into subsequent levels, 
breaking the required comparison invariant.

\begin{algorithm}[h]
  \caption{Correction Word $V_{CW}$ Generation ($\Pi_{\text{ComputeVCW}}$)}
  \label{alg:ComputeVCW}
  
  \textbf{Input:} The dealer inputs the $(i-1)$-th layer $V_{\alpha}$, path bit $\alpha_{i}$, payload $\beta^{\ell_{\text{out}}}$, seeds vector $\vec{v}$ and control bits $t^{(i-1)}_1,t^i_1$. \\[0.5ex] 
  \textbf{Output:} The dealer outputs the $i$-th layer $V_{\alpha}$ and correction word $V_{CW}$.
  \vspace{0.3em} 
  
  \begin{algorithmic}[1] 
    \State Parse $v = v^{L}_0 \| v^{R}_0 \| v^{L}_1 \| v^{R}_1 \| v^{L}_2 \| v^{R}_2$.
    \If{$\alpha_{i} = 0$} $\text{Keep} \leftarrow L$, $\text{Lose} \leftarrow R$.
    \Else \ $\text{Keep} \leftarrow R$, $\text{Lose} \leftarrow L$.
    \EndIf
    \If{$t^{(i-1)}_1 = 1$}
    \State $V_{CW} \leftarrow V_{\alpha} + \text{C}_{\mathbb{G}}(v^{Lose}_0) + \text{C}_{\mathbb{G}}(v^{Lose}_2) - 2 \cdot \text{C}_{\mathbb{G}}(v^{Lose}_1)$.
    \If{$\text{Lose} = \text{L}$} $V_{CW} \leftarrow V_{CW} - 2 \cdot \beta$.
    \EndIf
    \State $V_{\alpha} \leftarrow V_{\alpha} + \text{C}_{\mathbb{G}}(v^{Keep}_0) + \text{C}_{\mathbb{G}}(v^{Keep}_2) - 2 \cdot \text{C}_{\mathbb{G}}(v^{Keep}_1) - V_{CW}$
    \If{$t^{(i)}_1 = 0$} $V_{\alpha} \leftarrow \mathsf{Post}(V_{\alpha})$.
    \EndIf
    \Else 
    \State $V_{CW} \leftarrow -V_{\alpha} + \text{C}_{\mathbb{G}}(v^{Lose}_1) - \mathsf{Post}(\text{C}_{\mathbb{G}}(v^{Lose}_0)) - \mathsf{Post}(\text{C}_{\mathbb{G}}(v^{Lose}_2)) $. 
    \If{$\text{Lose} = \text{L}$} $V_{CW} \leftarrow V_{CW} + \beta$.
    \EndIf
    \State $V_{\alpha} \leftarrow V_{\alpha} + \mathsf{Post}(\text{C}_{\mathbb{G}}(v^{Keep}_0)) + \mathsf{Post}(\text{C}_{\mathbb{G}}(v^{Keep}_2)) -  \text{C}_{\mathbb{G}}(v^{Keep}_1) + V_{CW}$.
    \If{$t^{(i)}_1 = 1$} $V_{\alpha} \leftarrow V_{\alpha} \cdot 2$.
    \EndIf
    \EndIf
    \State \textbf{return} $V_{CW}, V_{\alpha}$ 
  \end{algorithmic}
\end{algorithm}

To resolve this structural failure, our core 
intuition uses the same convention as the final
DPF correction. During the generation of $V_{CW}$, $P_0$ uses upward
rounding and $P_2$ uses downward rounding, corresponding to
$\rho=0$. During DCF evaluation at level $i$, the parties compute the corrected local
values modulo $Q$ and set $\rho_i=\operatorname{bit}(V_{CW}^{(i)})$. Thus,
$\mathsf{Post}(z_b)$ denotes
$\mathsf{Post}_b(z_b;\rho_i)$ for $b\in\{0,2\}$.

By replacing the binary alternating multiplier with the asymmetric 
linear combination $\frac{1}{2}V_0 - V_1 + \frac{1}{2}V_2$, we guarantee 
that identical off-path values ($V_0 = V_1 = V_2$) sum exactly to zero, 
cleanly eliminating the residue $\Delta$.  
To sustain the 
required invariant on the target path, 
Algorithm \ref{alg:ComputeVCW} explicitly 
conditions the 
$V_{CW}$ generation (Lines 5–17) on the 
control states $t_1^{i-1}$ and $t_1^i$. 
By precisely coordinating this generation 
logic with $\mathsf{Post}(\cdot)$, our
protocol successfully neutralizes residues 
across all deviating parties while correctly 
accumulating the comparison payload $V_\alpha$ 
along the target path. This structure 
highlights a fundamental theoretical advantage. While theoretical multi-party expansions by Boyle \cite{Bolye0} incur an impractical $O(2^{n/2})$ complexity for key generation and evaluation, our protocol achieves these native capabilities while strictly maintaining the logarithmic efficiency. Algorithm \ref{alg:DCF_Gen} details the complete key generation process based on DPF.

\begin{algorithm}[h]
  \caption{Three-Party DCF Key Generation ($\text{Gen}^{\ell_{\text{in}}, \ell_{\text{out}}}_{DCF}$)}
  \label{alg:DCF_Gen}
  \textbf{Input:} The dealer input path $\alpha^{\ell_{\text{in}}}$ and payload $\beta^{\ell_{\text{out}}} \in \mathbb{Z}_{2^{\ell_{\text{out}}}}$.\\
  \textbf{Output:} The dealer output $(\setlength{\arraycolsep}{1pt} \renewcommand{\arraystretch}{0.5} \begin{array}{c} 3 \\ 3 \end{array})$-shared DCF keys.
  \begin{algorithmic}[1]
    \State Initialize $(s_b^{(0)}, t_b^{(0)}, u_b^{(0)})_{b \in [0,2]}$ as Lines 1--3 in Algorithm \ref{alg:DPF_Gen} and let $V_{\alpha}^{(0)} \leftarrow 0$.
    \For{$i = 1$ to $n$}
      \Statex \hspace{1.5em} $s_j^L \| t_j^L \| u_j^L \| v_j^L \| s_j^R \| t_j^R \| u_j^R \| v_j^R \leftarrow G(s_j^{(i-1)})$ for $j \in [0,2]$.
      \State Invoke the per-level DPF update in Algorithm \ref{alg:DPF_Gen} to derive the party roles, the DPF correction word $CW_{DPF}^{(i)}$, and the next seed/control state $(s_b^{(i)}, t_b^{(i)}, u_b^{(i)})_{b \in [0,2]}$.
      \State Let $\vec{v}^{(i)} = v_0^L \| v_0^R \| v_1^L \| v_1^R \| v_2^L \| v_2^R$.
      \State $(V_{CW}^{(i)}, V_{\alpha}^{(i)}) \leftarrow \Pi_{\text{ComputeVCW}}\big(V_{\alpha}^{(i-1)}, \alpha_i, \beta, $
      \Statex \hspace{10em} $\vec{v}^{(i)}, t_1^{(i-1)}, t_1^{(i)}\big)$.
      \State $CW^{(i)} \leftarrow CW_{DPF}^{(i)} \| V_{CW}^{(i)}$.
    \EndFor
    \State Compute $CW^{(n+1)}$ as Lines 30--33 in Algorithm \ref{alg:DPF_Gen}.
    \State Let $k_b = s_b^{(0)} \| CW^{(1)} \| \cdots \| CW^{(n+1)}$ for $b \in [0,2]$.
    \State \textbf{return} $(k_0, k_1, k_2)$.
  \end{algorithmic}
\end{algorithm}

In the online phase, our DCF evaluation reuses 
the traversal as Algorithm \ref{alg:DPF_Eval}. 
At level $i$, each party updates its local $(s,t,u)$ state 
exactly as DPF and then accumulates one scalar comparison value. 
$v_b$ denote the node value on the branch selected by $x[i]$. 
The local running state is updated as
\begin{equation}
\label{eq:dcf-3eval}
  V_b \leftarrow V_b +
  \begin{cases}
    \mathsf{Post}\left( \text{C}_{\mathbb{G}}(v_b) + t_b^{(i-1)} \cdot V_{CW}^{(i)} \right), & b \in \{0,2\},\\
    -\left( \text{C}_{\mathbb{G}}(v_b) + t_b^{(i-1)} \cdot V_{CW}^{(i)} \right), & b = 1.
  \end{cases}
\end{equation}

After the last level, the accumulated local value is the final DCF share.

\begin{algorithm}[h]
  \caption{Three-Party DCF Evaluation ($\text{Eval}^{n, \ell_{\text{out}}}_{DCF}$)}
  \label{alg:DCF_Eval}
  \makecell[l]{\textbf{Input: }{$P_b$ inputs a DCF key $k_b$ and a public input $x^{n}$.}}\\
  \makecell[l]{\textbf{Output: }{$P_b$ outputs an additive share $\llbracket res \rrbracket_b$.}}
  \begin{algorithmic}[1]
    \State Parse $k_b = s_b^{(0)} \| CW^{(1)} \| \cdots \| CW^{(n+1)}$.
    \State Initialize $(t^{(0)},u^{(0)})$ exactly as in Algorithm \ref{alg:DPF_Eval} and let $V_b^{(0)} \leftarrow 0$.
    \For{$i = 1$ to $n$}
      \State Parse $CW^{(i)} = CW_{DPF}^{(i)} \| V_{CW}^{(i)}$.
      \State Expand the current seed as in Algorithm \ref{alg:DCF_Gen}, apply the DPF correction logic from Algorithm \ref{alg:DPF_Eval} on the branch selected by $x[i]$, and obtain the next local state $(s_b^{(i)}, t_b^{(i)}, u_b^{(i)}, v_b^{(i)})$.
      \State Update $V_b^{(i)}$ using Equation \ref{eq:dcf-3eval} with $v_b \leftarrow v_b^{(i)}$.
    \EndFor
    \State \textbf{return} $\llbracket res \rrbracket_b \leftarrow V_b^{(n)}$
  \end{algorithmic}
\end{algorithm}

\textbf{DCF Complexity.} Suppose that the input length is $n$, $\lambda$ is 
the security parameter, and $\ell$ is the length of the output payload 
$\beta$. The key size of the three-party DCF is 
$n(2 \lambda + \ell + 4) + \lambda +  \ell + 1$ bits. Its online phase preserves the same
single GGM traversal and requires $n$ calls of PRG. 
Correctness and security proofs are detailed in Appendices \ref{appendix:correctness} and \ref{appendix:security}, respectively.

\section{Building Nonlinear Protocols}
\label{sec:method2}
This section presents our FSS-based nonlinear protocols, centered on a 3-round DReLU protocol and an efficient LUT protocol. We maintain the semi-honest model established in Section \ref{sec:method}. Detailed complexity analyses and formal security proofs for these protocols are deferred to Appendices \ref{appendix:complexity} and \ref{appendix:security}, respectively.

\subsection{DReLU}\label{sec:Drelu}
DReLU implements signed comparison through the most significant bit (MSB). For $x\in\mathbb{Z}_{2^\ell}$,
\begin{equation}
  \label{eq:Drelu} 
  \begin{aligned}
    \text{DReLU}(x) = 1 \{x < 2^{\ell-1} \} = 1 - \text{MSB}(x) .
  \end{aligned}
\end{equation}
Building on prior frameworks \cite{cryptflow2, SIGMA, Falcon}, the MSB of a shared value $x = x_0 + x_1$ can be computed via:
\begin{equation}
  \label{eq:MSB} 
  \begin{aligned}
    \text{MSB}(x) = \text{MSB}(x_0) \oplus \text{MSB}(x_1) \oplus 1 \{ y_0 + y_1 \geq 2^{\ell - 1}\} ,
  \end{aligned}
\end{equation}
where $y_0$ and $y_1$ denote the lower $\ell-1$ bits of $x_0$ and $x_1$, respectively. To enable MSB$(x)$ computation across the offline phase, we mask the input $x$ with a random $r$ and transform Equation \ref{eq:MSB} into:
\begin{multline}
  \label{eq:MSB_last}
  \mathrm{MSB}(x) = \mathrm{MSB}(\hat{x}) \oplus \mathrm{MSB}(2^{\ell}-r) \\
  \oplus 1\{ \hat{y}_0 > 2^{\ell - 1} - \hat{y}_1 - 1\},
\end{multline}
where $\hat{x} = x + r$, $\hat{y_0} = \hat{x} \bmod 2^{\ell-1}$, and $\hat{y_1} = (2^{\ell}-r) \bmod 2^{\ell-1}$. The first term is computed locally, the second is precomputed by the dealer, and the third is securely evaluated via $\Pi_{\text{DCF}}$ on the public masked value $\hat{y_0}$.

In Algorithm \ref{alg:drelu}, during preprocessing, 
the dealer generates and distributes the correlated randomness, 
specifically the $\langle c \rangle (\text{i.e., the MSB}(2^{\ell} - r))$, 
the mask $\langle r \rangle$ and the DCF keys. In the online phase, 
after reconstructing the masked input $\hat{x}$, the parties evaluate DCF and convert 
the resulting Boolean MSB share with $\mathcal{F}_{\text{B2A}}$. 
As shown in Table \ref{tab:drelu_complexity}, $\Pi_{\text{DReLU}}$ requires 
only 3 online rounds, achieving a 2.3$\times$ reduction in round complexity compared to Mosformer.

\begin{algorithm}[h]
  \caption{DReLU ($\Pi_{\text{DReLU}}$)}
  \label{alg:drelu}
  
  \textbf{Input: } $P_b$ inputs $\binom{3}{2}$-shared $\langle x \rangle$, where $x \in \mathbb{Z}_{2^\ell}$. \\
  \textbf{Output: } $P_b$ outputs $\binom{3}{2}$-shared $\langle w \rangle$, where $w = \Pi_{\text{DReLU}}(x)$.
  
  \vspace{0.3em} 
  \textbf{[Preprocessing]} The Dealer does:
  \begin{algorithmic}[1]
    \State Randomly sample $r \stackrel{\$}{\leftarrow} \mathbb{Z}_{2^\ell}$ and $\llbracket r \rrbracket_0$, $\llbracket r \rrbracket_1$, $\llbracket r \rrbracket_2 \stackrel{\$}{\leftarrow} \mathbb{Z}_{2^\ell}$ such that $\llbracket r \rrbracket_0 + \llbracket r \rrbracket_1 + \llbracket r \rrbracket_2 = r$.
    \State Compute $c \leftarrow \mathrm{MSB}(2^\ell - r)$, $y \leftarrow 2^\ell - 1 - \left( (2^\ell - r) \bmod 2^{\ell-1} \right)$.
    \State Sample $\llbracket c \rrbracket_0$, $\llbracket c \rrbracket_1$, $\llbracket c \rrbracket_2$ such that $\llbracket c \rrbracket_0 \oplus \llbracket c \rrbracket_1 \oplus \llbracket c \rrbracket_2= c$ over $\mathbb{Z}_2$.
    \State The dealer invokes $\Pi_{\text{DCF}}(y,1)$ to get DCF keys $(k_0,k_1,k_2)$ and sends $(k_b,\llbracket r \rrbracket_b, \llbracket c \rrbracket_b, \llbracket r \rrbracket_{b+1}, \llbracket c \rrbracket_{b+1})$ to $P_{b}$.
  \end{algorithmic}
  
  \vspace{0.3em}
  \textbf{[Evaluation] } Upon receiving $\langle x \rangle$, the party $P_{b}(b \in \mathbb{Z}_3)$ does:
  \begin{algorithmic}[1]
  \State Locally compute the share of $\langle \hat{x} \rangle \leftarrow \langle x \rangle + \langle r \rangle$.
  \State Parties invoke $\mathcal{F}_{\text{open}}(\langle \hat{x} \rangle)$ to obtain $\hat{x}$. 
  \State Parties invoke $\Pi_{\text{DCF}}(k_b,\hat{x} \bmod 2^{\ell-1})$ to obtain additive shares $\llbracket res \rrbracket_b$ and then invoke $\mathcal{F}_{\text{reshare}}(\llbracket res \rrbracket)$ to obtain RSS shares $\langle res \rangle$.
  \State Compute Boolean shares $\langle w \rangle \leftarrow (\langle c \rangle + \langle res \rangle + \mathrm{MSB}(\hat{x})) \bmod 2$.
  \State Invoke $\mathcal{F}_{\text{B2A}}(\langle w \rangle)$ to obtain arithmetic shares $\langle w' \rangle$.
  \State \textbf{return} $\langle w' \rangle$
  \end{algorithmic}
\end{algorithm}

\subsection{Lookup Table}\label{sec:lut}
Evaluating nonlinear functions remains a primary performance bottleneck in secure inference. 
Existing solutions typically rely on either spline approximations or lookup tables (LUT). 
Spline methods require $O(k)$ secure comparisons to select an interval and can reduce 
model accuracy \cite{wagh2022pika}.
To guarantee exact computation, we instead use LUT.

In Algorithm \ref{alg:LUT}, during preprocessing, the dealer samples a random offset $r$ 
and distributes DPF keys programmed with a payload of 1 at index $r$. 
Each party $P_b$ then expands its key over the domain into a shared one-hot vector 
$\vec{v}$ with $\vec{v}[r]=1$.

In the online phase, the parties open the masked input $\hat{x} = x - r$. To align the precomputed one-hot vector with the true input, 
$P_b$ locally performs a circular shift on $\vec{v}$ by $\hat{x}$ positions to produce a shifted vector $\vec{u}$ with $\vec{u}[x] = 1$, and computes one inner product with public table $\vec{T}$.

The specific domain sizes, key sizes, and memory overhead for each LUT-based nonlinear protocol are detailed in Appendix~\ref{appendix:lut_overhead}.

\begin{algorithm}[h]
  \caption{Lookup Table ($\Pi_{\mathrm{LUT}}$)}
  \label{alg:LUT}
  
  \textbf{Input: } $P_b$ inputs $\binom{3}{2}$-shared $\langle x \rangle$ and table $\vec{T}$, where $x \in \mathbb{Z}_{2^\ell}$. \\
  \textbf{Output: } $P_b$ outputs $\binom{3}{2}$-shared $\langle w \rangle$, where $w = \Pi_{\mathrm{LUT}}(x,\vec{T})$.
  
  \vspace{0.3em} 
  \textbf{[Preprocessing]} The Dealer does:
  \begin{algorithmic}[1] 
    \State Randomly sample $r \stackrel{\$}{\leftarrow} \mathbb{Z}_{2^\ell}$ and $\llbracket r \rrbracket_0$, $\llbracket r \rrbracket_1$, $\llbracket r \rrbracket_2 \stackrel{\$}{\leftarrow} \mathbb{Z}_{2^\ell}$ such that $\llbracket r \rrbracket_0 + \llbracket r \rrbracket_1 + \llbracket r \rrbracket_2 = r$.
    \State Invoke $\Pi_{\mathrm{DPF}}(r,1)$ to get DPF keys ($k_0,k_1,k_2$), and send $(\llbracket r \rrbracket_b, k_b)$ to $P_{b}$. 
    \State Upon receiving $k_b$, the parties perform a global evaluation across the domain to obtain the shared vector $\vec{v}$, where $\vec{v}[i] \leftarrow \Pi_{\mathrm{Eval}}(k_b, i)$ for $i \in \{0, \dots, 2^\ell-1\}$.
  \end{algorithmic}
  
  \vspace{0.3em}
  \textbf{[Evaluation]} Upon receiving $\langle x \rangle$, the party $P_{b}(b \in \mathbb{Z}_3)$ does:
  \begin{algorithmic}[1] 
    \State Compute $\langle \hat{x} \rangle \leftarrow \langle x \rangle - \langle r \rangle$.
    \State The parties jointly invoke $\mathcal{F}_{\mathrm{open}}(\langle \hat{x} \rangle)$ to obtain $ \hat{x} $. 
    \State Compute $\vec{u} \leftarrow \vec{v} \gg {\hat{x}}$ and $\llbracket w \rrbracket \leftarrow \sum_{i=0}^{2^\ell-1} (T[i] \cdot \vec{u}[i])$.
    \State $P_{b}$ invokes $\mathcal{F}_{\mathrm{reshare}}(\llbracket w \rrbracket)$ to obtain $\langle w \rangle$.
    \State \textbf{return} $\langle w \rangle$
  \end{algorithmic}
\end{algorithm}

\begin{table}[h]
  \centering 
  \caption{\textbf{Online complexity comparisons of $\Pi_{\text{DReLU}}$ with Falcon (PETS'21) and Mosformer (CCS'25) under semi-honest settings}}
  \label{tab:drelu_complexity} 
  \begin{threeparttable}
    \begin{tabular}{@{}ccc@{}} 
      \toprule 
      \textbf{Protocol}               & \textbf{Rounds}                                                                 & \textbf{Comm.Cost (bits)}                                                      \\
      \midrule 
      Falcon  & $5 + \log l$                                                          & $3\ell+1+\left( \log l + 1 \right) \log p$                  \\
      \addlinespace 
      
      Mosformer                   & 7                                                                     & $5\ell + 2(\ell- 1)\log \ell$                                            \\
      \addlinespace
      \textbf{Ours}                   & \textbf{3}                                                                     & $\mathbf{4\ell}$                                            \\
      \bottomrule 
    \end{tabular}
    
\begin{tablenotes}[para, flushleft] 
      \footnotesize 
      Values are cited from \cite{Falcon,Mosformer}. $l$ denotes the bit length of the input and $p$ is the prime number. 
    \end{tablenotes}
  \end{threeparttable}
\end{table}

\subsection{Other Nonlinear Functions}\label{sec:other-nonlinear}
Based on $\Pi_{\text{DReLU}}$, we first construct Max and ReLU functions. We then build inversion, reciprocal square root, GELU, Softmax, and LayerNorm from $\Pi_{\text{LUT}}$ with $\Pi_{\text{DReLU}}$. These protocols complete the nonlinear operations used by PPML and are detailed in Appendix \ref{appendix:Secure 3PC Protocols}. 

\textbf{Max and ReLU.} 
Define $\text{Select}(x,r)=1\{x\geq0\}r$ 
by multiplying the arithmetic DReLU share by $r$. 
Then $\text{ReLU}(x)=\text{Select}(x,x)$ and $\text{Max}(x,y)=\text{Select}(x-y,x-y)+y$.

\textbf{Inverse and Reciprocal Square Root.} Adopting the Mosformer \cite{Mosformer} domain reduction strategy, our protocol employs $\Pi_{\text{LUT}}$ to achieve secure computation of $\Pi_{\text{Inverse}}$ and $\Pi_{\text{Rsqrt}}$. The core mechanism operates by using an interval selection protocol to identify the distribution range of $x$, which is then linearly assigned to the compact subdomain $\left[1/b, 1\right]$. The final lookup table has a size of $(1 - 1/b) \cdot 2^f$, where $f$ denotes the precision of the lookup table.

\textbf{GELU.} For $\text{GELU}(x)=0.5x(1+\tanh(\sqrt{2/\pi}(x+0.044715x^3)))$, we follow SIGMA~\cite{SIGMA} 
and evaluate $\tanh$ with a range-limited $\Pi_{\text{LUT}}$.

\textbf{Softmax.} Given an input vector $\vec{x} \in R^k$, the function is defined as: $\text{softmax}(x)[i] = \frac{\exp\left(x[i] - x^{max} \right)}{\sum_{j=0}^{k-1} \exp\left(x[j] - x^{max} \right)}$, where $x^{max}$ is the max element of the input vector $\vec{x}$. As the main component of the self-attention mechanism, the secure softmax computation consists of three modules: $(\text{i})$ the maximum value selection module. We calculate the maximum through $\lceil log_2^k \rceil$ rounds of interaction using the $\Pi_{\text{Select}}$. $(\text{ii})$ the exponentiation module. This module adopts the approximation method proposed by BOLT \cite{Bolt}, implemented collaboratively through $\Pi_{\text{Select}}$ and $\Pi_{\text{LUT}}$. $(\text{iii})$ the division module. 

\textbf{LayerNorm.}  We compute $\text{LayerNorm}(x)[i]=\gamma(x[i]-\mu)/\sigma+\beta$ using 
$\Pi_{\text{Rsqrt}}$ for $1/\sigma$, in which $\gamma$ and $\beta$ are trained parameters.

\section{Evaluation}
\label{sec:eval}
\subsection{Experiment Setups}
We implement our framework\footnotemark in C++ and utilize 
OpenMP for multi-threading. We run three 
Ubuntu 22.04 VMs on an Intel Core i9-14900K host with 64~GB RAM and 8 threads per party. 
Following Mosformer~\cite{Mosformer}, Linux \texttt{tc} emulates 
LAN (1~Gbps, 0.5~ms) and WAN (400~Mbps, 4~ms) links.

\textbf{Specific Parameters.} We adopt the fixed-point representation and modulus conversion from Mosformer. Linear operations execute over the ring $\mathbb{Z}_{2^{64}}$ with 16-bit fractional precision. For non-linear protocols, $\Pi_{\text{DReLU}}$, $\Pi_{\text{Softmax}}$, and $\Pi_{\text{Rsqrt}}$ operate over $\mathbb{Z}_{2^{32}}$ with 12-bit precision, while $\Pi_{\text{ReLU}}$ and $\Pi_{\text{GELU}}$ utilize $\mathbb{Z}_{2^{16}}$ with 6-bit precision. The computational security parameter $\lambda$ for DPF and DCF is set to 128. For $\Pi_{\text{Inv}}$ and $\Pi_{\text{Rsqrt}}$, the scaling base $b$ is fixed at 256.

\textbf{Models and Datasets.} We evaluate our scheme across BERT-base \cite{bert}, GPT2-base \cite{gpt} and Llama2-7B \cite{meta2023llama2}. Pre-trained weights and model configurations are sourced directly from Hugging Face (detailed in Appendix \ref{appendix:model}). For BERT-base, we evaluate inference accuracy on the QNLI, RTE, and STS-B tasks from the GLUE benchmark \cite{glue}. QNLI and RTE are classification tasks, while STS-B is assessed as a regression task using Pearson and Spearman correlation coefficients. For GPT2-base, we measure the perplexity on the WikiText-103 dataset \cite{complexity}. Finally, to demonstrate scalability to billion-parameter models, we evaluate Llama2-7B on the Lambada dataset \cite{paperno2016lambada} for next-word prediction.
\footnotetext[2]{The source code is available at \url{https://github.com/FLL-jyz/3PC-FSS-for-STI}, 
including all reimplemented baselines under the same cryptographic backend and
tensor framework to ensure fair comparison.}

\subsection{Microbenchmarks}
\textbf{Baselines.} This section presents microbenchmarks on three-party FSS and nonlinear functions.
We adopt the schemes by Zyskind et al. \cite{zyskind2024high} and Mosformer \cite{Mosformer} as baselines: 
the former represents the most efficient existing three-party DPF construction, 
while the latter constitutes the SOTA 3PC framework in the semi-honest setting. 
While Mosformer provides malicious security, we benchmark it under its own
official semi-honest configuration, which disables the MAC and consistency
checks through a built-in flag rather than any modification of ours.
As both systems thus run without MAC or consistency checks, the measured
speedup stems from protocol design, not from omitting malicious-security overhead.
Since the offline computation of Mosformer and the work of Zyskind et al. are unavailable,
we reimplement both in the same environment to ensure a fair comparison.

\textbf{Three-Party FSS.}
Table \ref{tab:TFSS} benchmarks our three-party FSS against Zyskind et al. on 32-bit inputs and outputs under the semi-honest setting. Because their design lacks native DCF support, direct baseline comparisons remain strictly limited to DPF. Across all tested inputs, our DPF accelerates key generation by 1.3$\times$ and online evaluation by 2.0$\times$. Internally, due to the additional judgment branches introduced by DCF, our DCF incurs approximately 2.0$\times$ the latency of our DPF in both generation and evaluation phases, confirming the comparison extension introduces only a strict constant overhead.

\begin{table}[htbp]
\centering
\caption{Comparison of three-party FSS with Zyskind et al. under semi-honest settings.}
\label{tab:TFSS}
\resizebox{\linewidth}{!}{%
\begin{tabular}{c c c c }
\toprule
\textbf{\#Inputs} & \textbf{Scheme} & \textbf{Gen Runtime (s)} & \textbf{Eval Runtime (s)}  \\
\midrule
\multirow{3}{*}{$10^3$} & Zyskind et al. (CCS,2024)   & 0.022  & 0.009    \\
       & DPF (Ours) & 0.017  & 0.005   \\
       & DCF (Ours)  & 0.042  & 0.012   \\
\midrule
\multirow{3}{*}{$10^4$} & Zyskind et al. (CCS,2024)   & 0.215  & 0.094    \\
       & DPF (Ours) & 0.167  & 0.048   \\
       & DCF (Ours)  & 0.413  & 0.116    \\
\midrule
\multirow{3}{*}{$10^5$} & Zyskind et al. (CCS,2024)   & 2.286  & 0.936   \\
       & DPF (Ours) & 1.719  & 0.476   \\
       & DCF (Ours)  & 4.251  & 1.215     \\
\midrule
\multirow{3}{*}{$10^6$} & Zyskind et al. (CCS,2024)   & 22.941  & 9.231 \\
       & DPF (Ours) & 17.263  & 4.733  \\
       & DCF (Ours)  & 42.692  & 12.198    \\
\midrule
\bottomrule
\end{tabular}
}
\end{table}

\begin{table*}[h]
  \centering
  \caption{Comparison of secure CNNs based on $\Pi_{\text{DReLU}}$ with Mosformer under semi-honest settings}
  \label{tab:CNN}
  \begin{threeparttable}
    \begin{tabular}{@{} c c *{2}{c} *{2}{c} *{2}{c} *{2}{c} @{}}
  \toprule
  \multirow{2}{*}{\textbf{Model}} & \multirow{2}{*}{\textbf{Framework}} 
  & \multicolumn{2}{c}{\textbf{LAN (s)}} 
  & \multicolumn{2}{c}{\textbf{WAN (s)}} 
  & \multicolumn{2}{c}{\textbf{Comm. (GB)}} 
  & \multicolumn{2}{c}{\textbf{Rounds}} \\
  \cmidrule(lr){3-4} \cmidrule(lr){5-6} \cmidrule(lr){7-8} \cmidrule(lr){9-10}
  & & Offline & Online & Offline & Online & Offline & Online & Offline & Online \\
  \midrule

  \multirow{2}{*}{AlexNet} 
    & Mosformer 
      & 9681.26 & 3.94   
      & 11057.18 & 8.35   
      & 85.84 & 0.32     
      & 87040 & 128 \\
    & Ours   
      & 175.35  & 24.34    
      & 386.32 & 24.97  
      & 9.11   & 0.04  
      & 25856 & 40    \\
  \midrule

  \multirow{2}{*}{ResNet-50} 
    & Mosformer 
      & 27140.51 & 11.90  
      & 30952.71 & 26.43   
      & 237.12 & 1.00      
      & 243698 & 586 \\
    & Ours       
      & 477.31  & 69.03      
      & 970.87   & 71.90      
      & 25.18   & 0.17    
      & 40946   & 213   \\
  \bottomrule
\end{tabular}

    \begin{tablenotes}[para,flushleft]
      \small
      \item \textbf{Alex:} batch size 128, with input dimensions 3$\times$33$\times$33. \textbf{ResNet-50:} batch size 1, with input dimensions 3$\times$224$\times$224. 
    \end{tablenotes}
  \end{threeparttable}
\end{table*}

\textbf{DReLU.} 
Table \ref{tab:CNN} evaluates 
our $\Pi_{\text{DReLU}}$ protocol 
by benchmarking secure inference on 
AlexNet and ResNet-50, as 
their non-linear layers consist 
almost entirely of DReLU.

While Mosformer achieves lower online latency on these architectures, 
it attains this speed by imposing unacceptable offline storage overheads. 
As previously noted, its custom comparison protocol shifts FSS evaluations entirely 
into the preprocessing phase. For CNNs, this emulation strategy 
generates an impractical 85.84 to 237.12 GB of offline traffic. 

In contrast, our framework eliminates
this offline bottleneck and delivers 
a more balanced system footprint. 
During the online phase, we reduce 
communication by 6--8$\times$ and 
interaction rounds by 2.8--3.2$\times$ 
compared to Mosformer. In the offline phase, 
we decrease the execution time by 54.9--56.9$\times$ in 
LAN and 31.9--33.9$\times$ in WAN while 
shrinking offline communication by 
9.4$\times$. 

\textit{Discussion.} The online latency 
gap on CNNs stems from an 
inherent structural balance between 
local computation and network communication. 
In these relatively small models, 
the overhead of evaluating FSS operations 
online exceeds the benefit of reduced communication. 
Consequently, Mosformer, which shifts all FSS evaluations 
to preprocessing, achieves faster online execution 
in these scenarios.
However, our protocol degrades 
minimally when moving from LAN to WAN 
(e.g., 0.63s increase for 
AlexNet compared to a 4.41s spike for 
Mosformer), exhibiting superior network 
resilience. This resilience proves important  
when scaling to large STI workloads, 
where communication dominates 
latency. 


\textbf{Nonlinear Functions.} 
Table \ref{tab:all_comparisons} extends the comparison 
to other nonlinear protocols. Structurally, 
these operations are constructed by composing $\Pi_{\text{DReLU}}$ and $\Pi_{\text{LUT}}$. 
Since the previous section already established the efficiency of $\Pi_{\text{DReLU}}$, 
we first analyze $\Pi_{\text{LUT}}$ to support the subsequent comparisons.

For $\Pi_{\text{LUT}}$, both frameworks rely on local reads during the online phase, 
yielding nearly identical results (e.g., 0.02s for $10^4$ inputs). 
However, our design fundamentally bypasses the rotating-dealer strategy of Mosformer, 
accelerating offline preprocessing by up to 4.5$\times$ (607.47s vs. 132.57s) and 
reducing offline communication by 3.1$\times$.

For the remaining protocols ($\Pi_{\text{Softmax}}$, $\Pi_{\text{Inv}}$, $\Pi_{\text{GELU}}$, and $\Pi_{\text{Rsqrt}}$), 
the extreme preprocessing strategy in Mosformer 
yields a 2--5$\times$ advantage in online latency but 
inherently triggers an unacceptable offline bottleneck. 
In contrast, our framework resolves this imbalance. Specifically, $\Pi_{\text{Softmax}}$ 
achieves up to a 101.9$\times$ offline speedup in LAN and reduces 
offline communication by 17.4$\times$. Similarly, $\Pi_{\text{Inv}}$ and $\Pi_{\text{Rsqrt}}$ 
decrease offline runtime by over 7.6$\times$, while $\Pi_{\text{GELU}}$ is 
up to 30.3$\times$ faster, thereby ensuring a practical end-to-end solution.

\begin{table}[htbp] 
  \centering
  \caption{Comparison of nonlinear functions with Mosformer under semi-honest settings}
  \label{tab:all_comparisons}
  \resizebox{\linewidth}{!}{%
    \begin{tabular}{c c c c c c c c c}
      \toprule
      \multirow{2}{*}{\textbf{Protocol}} & 
      \multirow{2}{*}{\textbf{\#Inputs}} & 
      \multirow{2}{*}{\textbf{Framework}} & 
      \multicolumn{2}{c}{\textbf{LAN (s)}} & 
      \multicolumn{2}{c}{\textbf{WAN (s)}} & 
      \multicolumn{2}{c}{\textbf{Comm. (MB)}} \\
      \cmidrule(lr){4-5} \cmidrule(lr){6-7} \cmidrule(lr){8-9}
      & & & Offline & Online & Offline & Online & Offline & Online \\
      \midrule
      
      \multirow{4}{*}{\textbf{Softmax}} 
      & \multirow{2}{*}{$10^4$} 
      & Mosformer & 46.91 & 0.10 & 54.65 & 0.59 & 405.81 & 1.87 \\
      & & Ours      & 0.46  & 0.25 & 0.78  & 0.39 & 23.20  & 0.31 \\
      \cmidrule(lr){2-9}
      & \multirow{2}{*}{$10^5$} 
      & Mosformer & 463.89 & 0.27 & 541.16 & 1.03 & 4058.25 & 18.69 \\
      & & Ours      & 4.61   & 1.33 & 7.48   & 1.52 & 232.03  & 3.05 \\
      \midrule

      \multirow{4}{*}{\textbf{Inv}} 
      & \multirow{2}{*}{$10^4$} 
      & Mosformer & 101.43 & 0.05 & 109.35 & 0.14 & 416.01 & 2.56 \\
      & & Ours      & 13.29  & 0.18 & 13.64  & 0.20 & 26.43  & 0.27 \\
      \cmidrule(lr){2-9}
      & \multirow{2}{*}{$10^5$} 
      & Mosformer & 1055.72 & 0.36 & 1134.94 & 0.73 & 4160.12 & 25.56 \\
      & & Ours      & 134.09  & 1.83 & 137.34  & 1.88 & 264.26  & 2.67 \\
      \midrule

      \multirow{4}{*}{\textbf{GELU}} 
      & \multirow{2}{*}{$10^4$} 
      & Mosformer & 29.15 & 0.03 & 34.08 & 0.11 & 258.29 & 1.64 \\
      & & Ours      & 0.96  & 0.06 & 1.20  & 0.09 & 17.82  & 0.23 \\
      \cmidrule(lr){2-9}
      & \multirow{2}{*}{$10^5$} 
      & Mosformer & 185.94 & 0.17 & 235.17 & 0.43 & 2582.93 & 16.40 \\
      & & Ours      & 9.91   & 0.61 & 12.10  & 0.66 & 178.24  & 2.29 \\
      \midrule

      \multirow{4}{*}{\textbf{Rsqrt}} 
      & \multirow{2}{*}{$10^4$} 
      & Mosformer & 103.33 & 0.05 & 111.31 & 0.14 & 418.82 & 2.67 \\
      & & Ours      & 13.44  & 0.18 & 13.81  & 0.20 & 27.20  & 0.31 \\
      \cmidrule(lr){2-9}
      & \multirow{2}{*}{$10^5$} 
      & Mosformer & 1035.20 & 0.38 & 1114.95 & 0.76 & 4188.16 & 26.70 \\
      & & Ours      & 138.50  & 1.86 & 141.85  & 1.91 & 271.99  & 3.05 \\
      \midrule

      \multirow{4}{*}{\textbf{LUT}} 
      & \multirow{2}{*}{$10^4$} 
      & Mosformer & 54.96 & 0.02 & 55.19 & 0.03 & 12.02 & 0.11 \\
      & & Ours      & 13.20 & 0.02 & 13.26 & 0.03 & 3.83  & 0.04 \\
      \cmidrule(lr){2-9}
      & \multirow{2}{*}{$10^5$} 
      & Mosformer & 607.47 & 0.14 & 609.75 & 0.17 & 120.16 & 1.14 \\
      & & Ours      & 132.57 & 0.17 & 133.04 & 0.18 & 38.34  & 0.38 \\
      \bottomrule
    \end{tabular}%
  }
\end{table}

\begin{figure}[htbp] 
\centering 
\includegraphics[width=0.47\textwidth]{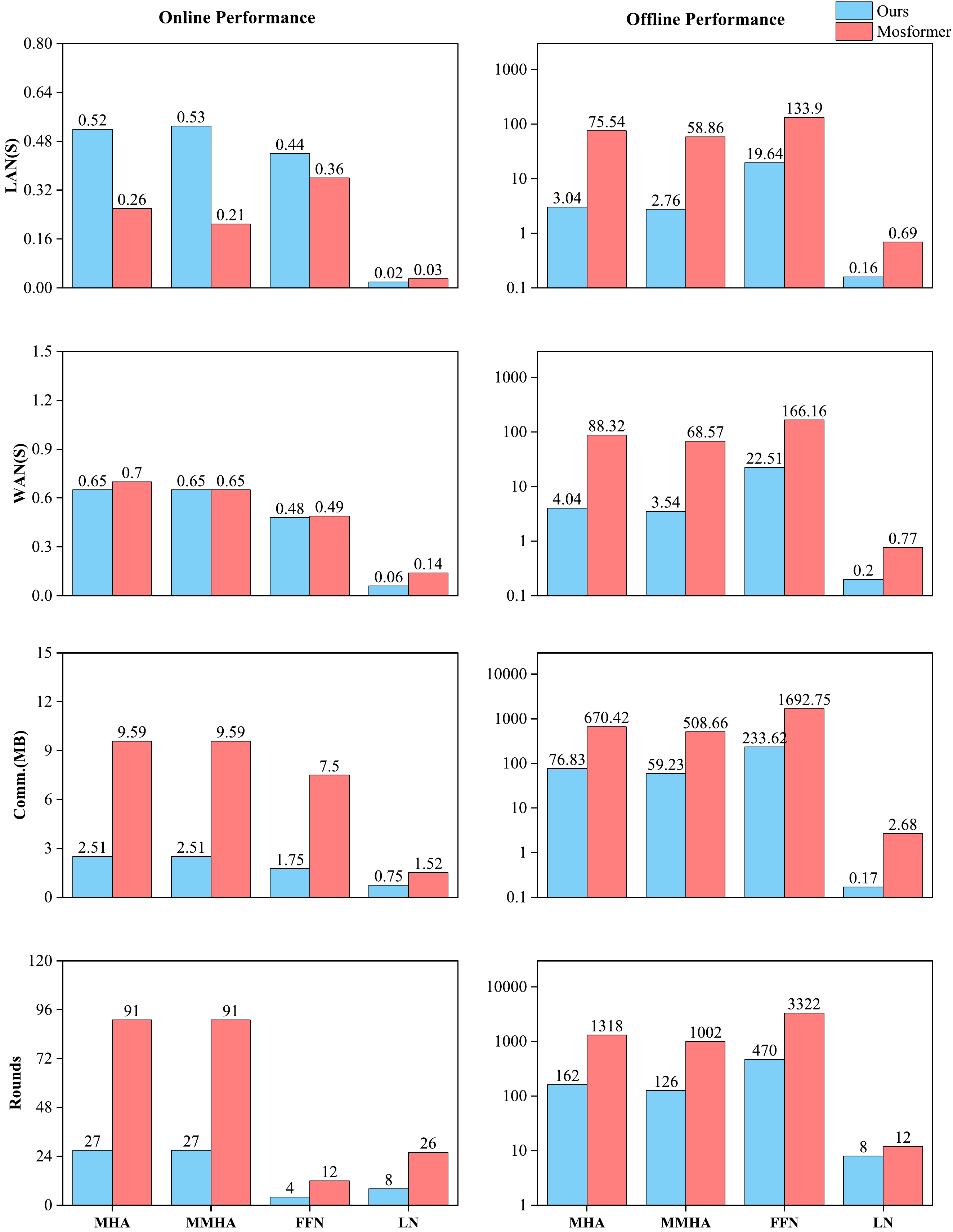} 
\caption{Comparison of the vanilla Transformer \cite{attention} with Mosformer, consisting of multi-head attention (MHA), masked MHA (MMHA), feed-forward networks (FFN), and LayerNorm (LN) under semi-honest settings.} 
\label{Fig.Transformer} 
\end{figure}

\textbf{Protocols on the Vanilla Transformer.}
As illustrated in Figure \ref{Fig.Transformer}, we evaluate transformer-based protocols, including multi-head attention (MHA), masked MHA (MMHA), layer normalization (LN), and feed-forward networks (FFN). Structurally, these protocols are constructed by composing linear operations with the previously analyzed nonlinear functions. Consequently, their performance strictly mirrors the established architectural trade-offs.

During the online phase, Mosformer achieves lower latency in LAN (e.g., 0.26s vs. 0.52s for MHA) by shifting computations offline. However, our framework closes this gap in WAN. By reducing online communication by up to 3.8$\times$ (2.51 vs. 9.59 MB) and interaction rounds by 3.4$\times$ (27 vs. 91), our design mitigates the impact of network latency, achieving comparable or superior online speeds in WAN (e.g., 0.65s vs. 0.70s for MHA). In the offline phase, our framework resolves the offline bottleneck inherent in Mosformer. Specifically, our design accelerates MHA offline generation by 24.8$\times$ in LAN (3.04s vs. 75.54s) and 21.8$\times$ in WAN (4.04s vs. 88.32s), achieving consistent speedups across MMHA, FFN, and LN. Overall, by eliminating impractical preprocessing overhead while maintaining competitive online latency, our framework delivers a highly practical solution for STI.

\begin{table*}[h]
  \centering
  \caption{Comparison of BERT/GPT2/Llama2-7B with 2PC frameworks under semi-honest settings}
  \label{tab:bert-gpt-2pc}
  \begin{threeparttable}
    \begin{tabular*}{\textwidth}{@{\extracolsep{\fill}} c c c c c c c c @{}}
  \toprule
  \multirow{2}{*}{\textbf{Model}} & \multirow{2}{*}{\textbf{Framework}} 
  & \multicolumn{2}{c}{\textbf{LAN (s)}} 
  & \multicolumn{2}{c}{\textbf{WAN (s)}} 
  & \multicolumn{2}{c}{\textbf{Comm. (GB)}}  \\
  \cmidrule(lr){3-4} \cmidrule(lr){5-6} \cmidrule(lr){7-8} 
  & & Offline & Online & Offline & Online  & Offline & Online  \\
  \midrule

  \multirow{5}{*}{\shortstack{BERT-base \\ (128 input tokens)}}
    & $\text{BOLT}^{\ast}$ 
      & - & 533.40  
      & - & 1014 
      & - & 59.61 \\
    & $\text{BumbleBee}^{\ast}$ 
      & - & 184.86 
       & - & 292.41 
      & - & 6.40 \\
    & $\text{SHAFT} ^{\dagger}$
      & 2032.29 & 70.92  
       & 5172.12 & 151.10  
      & 251.59 & 4.46  \\
    & $\text{SIGMA} ^{\dagger}$
      & 2307.11 & 83.88 
       & 5713.21 & 110.35 
      & 272.92 & 1.71 \\
    & Ours 
      & 219.60 & 54.67 
       & 360.13 & 60.31 
      & 11.26 & 0.28 \\
    
  \midrule

  \multirow{4}{*}{\shortstack{GPT2-base \\ (64 input tokens)}}
    & $\text{BumbleBee}^{\ast}$  
      & - & 123.91 
      & - & 189.62 
      & - & 2.77 \\
    & $\text{SHAFT} ^{\dagger}$ 
      & 1003.73 & 34.84  
      & 2551.30 & 85.09  
      & 124.00 & 2.08  \\
    & $\text{SIGMA} ^{\dagger}$ 
      & 1126.96 & 42.07 
      & 2789.55 & 60.24 
      & 133.22 & 1.08 \\
    & Ours  
      & 85.16 & 22.51 
      & 138.70 & 26.08 
      & 4.29 & 0.12 \\
      
  \midrule

  \multirow{2}{*}{\shortstack{Llama2-7B \\ (128 input tokens)}}
    & $\text{SIGMA} ^{\dagger}$ 
      & 152011.32 & 6084.24 
      & 387020.84 & 6863.45 
      & 18830.89 & 61.24 \\
    & Ours  
      & 1782.78 & 640.53 
      & 2994.71 & 690.54 
      & 97.11 & 3.46 \\
      
  \bottomrule
\end{tabular*}

    \begin{tablenotes}[para,flushleft]
      \small
      \item $\ast$ denotes that we utilize the data from \cite{Mosformer} to ensure a consistent evaluation. $\dagger$ denotes outsourced Beaver-triple preprocessing. The Llama2-7B row in this table uses 128 input tokens and is reported as a scalability study.
    \end{tablenotes}
  \end{threeparttable}
\end{table*}

\begin{table*}[h]
  \centering
  \caption{Comparison of BERT/GPT2/Llama2-7B with 3PC frameworks under semi-honest settings}
  \label{tab:bert-gpt-3pc}
  \begin{threeparttable}
    \begin{tabular*}{\textwidth}{@{\extracolsep{\fill}} c c c c c c c c @{}}
  \toprule
  \multirow{2}{*}{\textbf{Model}} & \multirow{2}{*}{\textbf{Framework}} 
  & \multicolumn{2}{c}{\textbf{LAN (s)}} 
  & \multicolumn{2}{c}{\textbf{WAN (s)}} 
  & \multicolumn{2}{c}{\textbf{Comm. (GB)}}  \\
  \cmidrule(lr){3-4} \cmidrule(lr){5-6} \cmidrule(lr){7-8} 
  & & Offline & Online & Offline & Online  & Offline & Online  \\
  \midrule

  \multirow{3}{*}{\begin{tabular}[c]{@{}c@{}}BERT-base\\ (128 input tokens)\end{tabular}} 
& PUMA & - & 364.49 & - & 806.87 & - & 31.36 \\
& Mosformer & 18846.88 & 36.39 & 21505.62 & 58.07 & 213.04 & 1.15 \\
& Ours & 219.60 & 54.67 & 360.13 & 60.31 & 11.26 & 0.28  \\
\midrule
\multirow{3}{*}{\begin{tabular}[c]{@{}c@{}}GPT2-base\\ (64 input tokens)\end{tabular}} 
& PUMA & - & 165.93 & - & 386.10 & - & 13.81 \\
& Mosformer & 7876.49 & 18.60 & 8914.20 & 31.03 & 83.15 & 0.45 \\
& Ours & 85.16 & 22.51  & 138.70 & 26.08 & 4.29 & 0.12  \\
\midrule
\multirow{2}{*}{\begin{tabular}[c]{@{}c@{}}Llama2-7B\\ (16 input tokens)\end{tabular}} 
& PUMA & - & 826.64   & - & 1303.63   & - & 29.03 \\
& Ours & 149.58 & 79.24 & 529.16 & 90.24 & 7.98 & 0.39 \\
\bottomrule
\end{tabular*}
    \begin{tablenotes}[para,flushleft]
      \small
      \item Due to evaluation-environment limits, PUMA can only be benchmarked on Llama2-7B with 16 input tokens in our setup. The 128-token Llama2-7B scalability comparison is therefore reported separately against SIGMA in Table \ref{tab:bert-gpt-2pc}.
    \end{tablenotes}
  \end{threeparttable}
\end{table*}
\subsection{Evaluation on STI}

\textbf{Baselines.}
We compare with semi-honest 2PC 
(BOLT, BumbleBee, SHAFT, and SIGMA) and 3PC (Mosformer and PUMA) architectures. 
For offline-free frameworks like PUMA, we compare only the online overheads.
To ensure a fair comparison, 
we reimplement SHAFT, SIGMA, and PUMA in the same environment. Finally, we compare 
the inference accuracy of our framework with plaintext PyTorch.

\textbf{Overall Performance.} 
Tables \ref{tab:bert-gpt-2pc} and 
\ref{tab:bert-gpt-3pc} show that our 
framework improves end-to-end 
efficiency across both 2PC and 3PC baselines, 
with substantial reductions in preprocessing overhead.

Compared to the 3PC state-of-the-art Mosformer, 
our framework delivers 
comparable online speeds with significantly 
lower network overhead. On BERT-base and 
GPT2-base, we reduce online communication 
by up to 4.1$\times$ (1.15 GB vs. 0.28 GB) 
while maintaining competitive online latency 
in WAN. We also reduce Mosformer's 
preprocessing runtime by up to 92.5$\times$
and offline communication by 19.4$\times$.
Furthermore, against PUMA in the 3PC setting, we reduce online latency by up 
to 7.4$\times$ in LAN and 12.5$\times$ in WAN, proving comprehensive superiority.

In the 2PC 
setting, while achieving a 1.5$\times$ 
LAN online speedup over SHAFT and up to 
a 2.3$\times$ WAN speedup over SIGMA, 
we substantially reduce the 
preprocessing overhead. For SIGMA 
on BERT-base, we reduce 2PC offline 
runtime by 10.5$\times$ and offline 
communication by 24.2$\times$.

Finally, evaluating 
the billion-parameter Llama2-7B model 
exposes scalability limitations 
in prior works. Due to memory constraints, 
PUMA can only run with 16 input 
tokens in our setup. Under this setting,
our framework achieves a 10.4$\times$ LAN 
speedup, a 14.4$\times$ WAN speedup, and a 
74.4$\times$ reduction in online 
communication compared to PUMA. 
SIGMA supports evaluation at 128 tokens,
while our framework reduces preprocessing 
runtime by 85.2$\times$ and communication 
by 193.9$\times$, eliminating 
the multi-terabyte offline bottleneck 
in large-model 2PC inference.

\textbf{Physical-machine Deployment.}
To validate our scheme under real network conditions,
we deploy each party on a separate physical host. One host is the Intel
Core i9-14900K machine reported before, and the other two each use an
Intel Core i7-13650HX 14-core processor and 16\,GB of RAM. 
The network across the hosts provides 138\,Mbps bandwidth
at 7.3\,ms RTT. Under this setup, we benchmark the online 
execution of one BERT-base Transformer layer with 8 threads for both frameworks.

\begin{table}[t]
  \centering
  \caption{Online performance of one BERT-base Transformer layer with 128 tokens input.}
  \label{tab:physical_deployment}
  \begin{tabular}{lcc}
    \toprule
    \textbf{Framework} & \textbf{Run time (s)} & \textbf{Comm. (MB)} \\
    \midrule
    Mosformer & 20.694 & 102.391 \\
    Ours      & 12.741 & 27.054 \\
    \bottomrule
  \end{tabular}
\end{table}

Table~\ref{tab:physical_deployment} shows that our framework achieves a
1.62$\times$ speedup and reduces communication by 3.78$\times$
relative to Mosformer in the online phase. The lower bandwidth in this deployment amplifies
the contribution of communication volume to end-to-end latency, which is
consistent with the stronger speedup observed here compared to the
controlled LAN and WAN settings.

\definecolor{aiblue}{HTML}{1f77b4}
\definecolor{aiorange}{HTML}{ff7f0e}
\definecolor{aigreen}{HTML}{2ca02c}
\definecolor{aired}{HTML}{d62728}

\begin{figure}[h]
\centering
\begin{subfigure}[t]{0.493\linewidth} 
\centering
\begin{tikzpicture}
\begin{axis}[
    ybar,
    bar width=14pt, 
    width=0.95\linewidth, 
    height=6.2cm, 
    ymin=1, 
    ymax=300000, 
    ymode=log,
    log basis y=10,
    ylabel={Beaver triples (GB)},
    ylabel style={font=\footnotesize, yshift=-2pt},
    symbolic x coords={BERT-128,GPT2-64,Llama2-128},
    xtick=data,
    xticklabel style={font=\scriptsize, rotate=25, anchor=east},
    ymajorgrids=true,
    grid style={dotted,gray!60},
    axis x line*=bottom,
    axis y line*=left,
    nodes near coords,
    every node near coord/.append style={font=\tiny, rotate=90, anchor=west, /pgf/number format/fixed, /pgf/number format/precision=2},
    enlarge x limits=0.25,
    area legend,
    legend style={
        draw=none, 
        fill=none, 
        font=\footnotesize, 
        at={(0.5,1.08)}, 
        anchor=south
    }
]
\addplot[fill=aiblue!85, draw=aiblue] coordinates {
    (BERT-128,500.36)
    (GPT2-64,246.72)
    (Llama2-128,37256.84)
};
\legend{SIGMA triple demand}
\end{axis}
\end{tikzpicture}
\caption{Offline Beaver-triple demand.}
\end{subfigure}
\hfill
\begin{subfigure}[t]{0.494\linewidth} 
\centering
\begin{tikzpicture}
\begin{axis}[
    width=0.82\linewidth, 
    height=6.2cm, 
    ybar=1.5pt, 
    bar width=8pt, 
    ymode=log, 
    log basis y=10,
    ymin=1, 
    ymax=400000, 
    ylabel={matMul time (s)},
    ylabel style={font=\footnotesize, yshift=-2pt},
    symbolic x coords={BERT-128,GPT2-64,Llama2-128},
    xtick=data,
    xticklabel style={font=\scriptsize, rotate=25, anchor=east},
    ymajorgrids=true,
    grid style={dotted,gray!60},
    axis x line*=bottom,
    axis y line*=left,
    enlarge x limits=0.25,
    nodes near coords,
    every node near coord/.append style={
        font=\tiny, 
        rotate=90, 
        anchor=west, 
        /pgf/number format/fixed, 
        /pgf/number format/precision=1,
        /pgf/number format/1000 sep={}
    }
]
\addplot[fill=aiblue!85, draw=aiblue] coordinates {
    (BERT-128,8.29)
    (GPT2-64,4.33)
    (Llama2-128,441.81)
};
\addplot[fill=aiorange!85, draw=aiorange] coordinates {
    (BERT-128,48.78)
    (GPT2-64,25.65)
    (Llama2-128,15450.65)
};
\end{axis}

\begin{axis}[
    width=0.82\linewidth, 
    height=6.2cm,
    ymin=0,
    ymax=45, 
    ylabel={matMul share (\%)},
    ylabel style={font=\footnotesize, yshift=4pt},
    symbolic x coords={BERT-128,GPT2-64,Llama2-128},
    xtick=\empty,
    axis y line*=right,
    axis x line=none,
    enlarge x limits=0.25,
    legend style={
        draw=none, 
        fill=none, 
        font=\scriptsize, 
        at={(0.5,1.08)}, 
        anchor=south, 
        legend columns=2, 
        /tikz/every even column/.append style={column sep=0.15cm}
    }
]
\addlegendimage{ybar, fill=aiblue!85, draw=aiblue, area legend}
\addlegendentry{3PC time}
\addlegendimage{ybar, fill=aiorange!85, draw=aiorange, area legend}
\addlegendentry{SIGMA time}

\addplot[aigreen, mark=*, mark options={solid, fill=white}, mark size=2pt, dashed, thick] coordinates {
    (BERT-128,3.22)
    (GPT2-64,4.31)
    (Llama2-128,6.88)
};
\addlegendentry{3PC share}

\addplot[aired, mark=square*, mark options={solid, fill=white}, mark size=1.8pt, dashed, thick] coordinates {
    (BERT-128,13.79)
    (GPT2-64,15.38)
    (Llama2-128,30.23)
};
\addlegendentry{SIGMA share}
\end{axis}
\end{tikzpicture}
\caption{Online matrix-multiplication time and share.}
\end{subfigure}
\caption{Matrix-multiplication pressure under SIGMA and ours over Llama2-7B with 128 input tokens. }
\label{fig:sigma_3pc_matmul_pressure}
\end{figure}
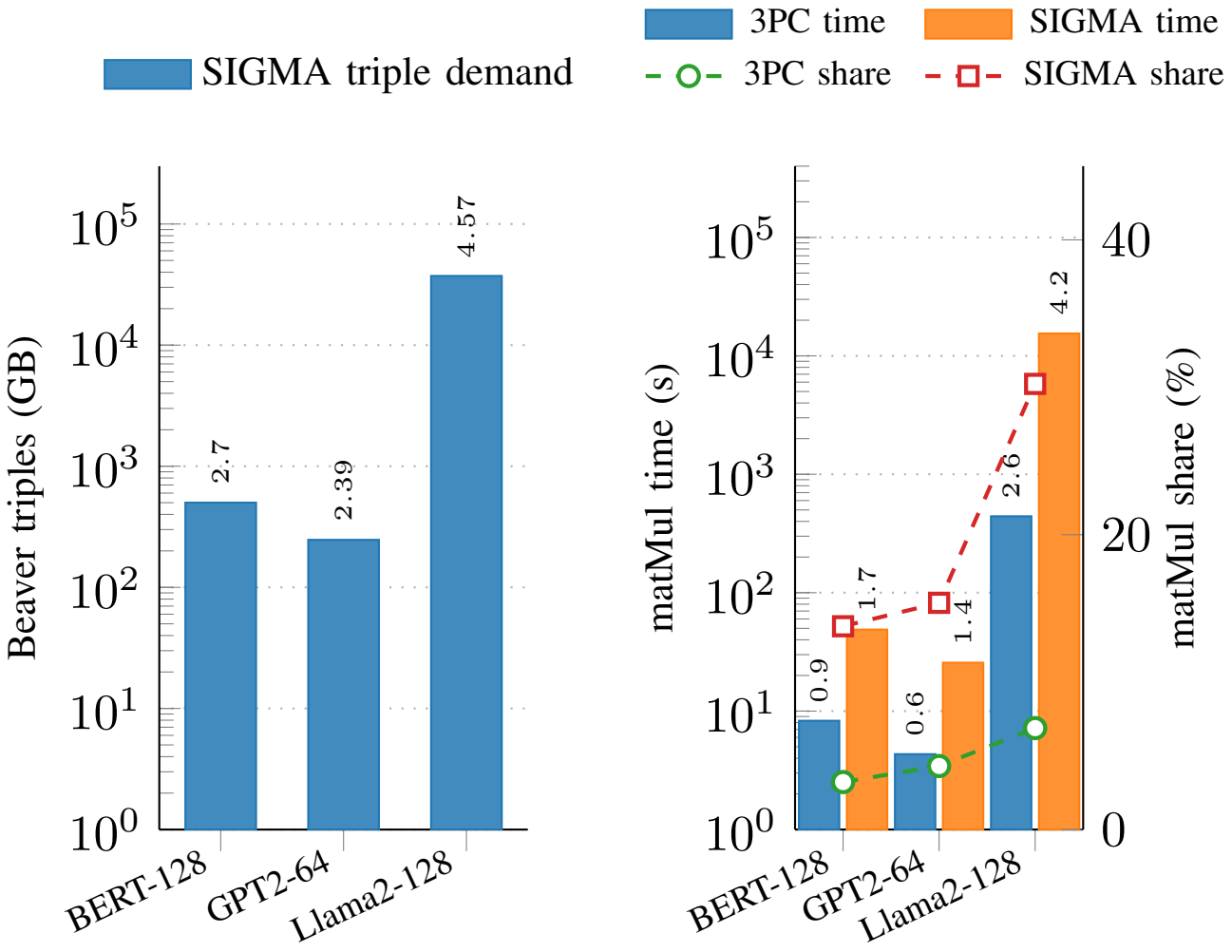

\textbf{Scalability Limits in STI.}
Scaling to 7 billion parameters 
exposes architectural bottlenecks in prior 
systems. For 2PC architectures like SIGMA, 
the primary barrier is the dependency 
on massive correlated randomness, which 
affects both offline storage and online 
execution. While our framework 
maintains a 1--2$\times$ online advantage 
over SIGMA on smaller models 
(e.g., BERT, GPT2), this gap widens to over
10$\times$ when scaling to Llama2-7B. 
Table \ref{tab:bert-gpt-2pc} illustrates 
this effect: on the 128-token Llama2-7B 
workload, SIGMA requires over 42 hours 
(152,011s) and 18.8 TB of offline traffic 
for a single evaluation. In contrast, 
our framework completes the same 
preprocessing phase in 1,782s with only 
97.11 GB of traffic. Figure 
\ref{fig:sigma_3pc_matmul_pressure} links 
SIGMA's slowdown to the extreme 
Beaver-triple demand for massive linear 
operations: its offline data footprint 
grows from 246.72 GB for GPT2-base 
to 37.25 TB for Llama2-7B, and its 
online matrix-multiplication overhead reaches
30.23$\%$. Our framework bounds 
this matrix-multiplication share below 
6.88$\%$, resolving this structural 
inefficiency.

For 3PC frameworks like PUMA, the bottleneck 
shifts from offline data generation to 
local matrix operations and communication 
rounds. When scaling Llama2-7B to a 128-token
sequence, PUMA exhausts our 64 GB system 
memory due to the massive intermediate 
tensor expansion required by the 
SwiGLU activation function. Both SIGMA 
and our framework handle this workload
within the same hardware constraints due 
to FSS-based compact LUT.

\textbf{Accuracy.} 
Table~\ref{tab:TriForce_accuracy} compares our fixed-point inference
with FP32 PyTorch. On BERT-base, the observed change stays within 0.15$\%$ on 
QNLI and within 0.0002 on STS-B, while the RTE variation is small enough that we do not interpret it as a stable gain. 
On GPT2-base, the perplexity increases by 2.4$\%$ on WikiText-103. 
On Llama2-7B, the absolute accuracy drop on Lambada is 2.17$\%$, from 69.82$\%$ to 67.65$\%$. 

The residual deviations are consistent with two constraints inherent to 
fixed-point MPC: the finite fractional precision and the piecewise approximations.
While linear operations retain 16-bit fractional precision over 
$\mathbb{Z}_{2^{64}}$, nonlinear 
protocols operate at reduced precision 
(12-bit for $\Pi_{\text{Softmax}}$ and $\Pi_{\text{Rsqrt}}$, 
6-bit for $\Pi_{\text{GELU}}$) to bound LUT sizes and 
communication costs. 
Consequently, successive truncation and LUT-based approximations 
inevitably accumulate rounding errors across deep network layers. 
This accumulated noise manifests differently depending on the metric: 
it slightly inflates continuous perplexity scores (e.g., GPT-2) and occasionally 
alters discrete argmax predictions (e.g., Llama2-7B). Overall, our framework 
preserves practical model quality while improving inference efficiency.

\begin{table}[h]
  \centering
  \caption{Accuracy comparison with PyTorch}
  \label{tab:TriForce_accuracy}
  \begin{threeparttable}
    \resizebox{\linewidth}{!}{%
      \begin{tabular}{cccccc}
        \toprule
        \textbf{Model} & \textbf{Dataset} & \textbf{Train Size} & \textbf{Val Size} & \textbf{PyTorch} & \textbf{Our} \\
        \midrule
        \multirow{3}{*}{BERT-base}
          & QNLI    & 105K   & 5463  & 89.97\% & 89.82\% \\
          & RTE     & 2.5k   & 277   & 61.73\% & 62.82\% \\
          & STS-B   & 5.7K   & 1500  & 0.8674  & 0.8672  \\
        \midrule
        GPT2-base
          & WikiText-103 & -- & 4456 & 33.91   & 34.72   \\
          \midrule
        Llama2-7B
          & Lambada & -- & 5153 & 69.82\%   & 67.65\%   \\
        \bottomrule
      \end{tabular}%
    }
  \end{threeparttable}
\end{table}

\textbf{Offline Overhead Analysis.}
While our framework significantly reduces offline overhead 
compared to prior works, the remaining cost is still non-negligible. 
Specifically, a single 128-token Llama2-7B
evaluation incurs 97.11 GB of offline
communication and requires 30 minutes 
of transfer in our WAN setting. The overhead grows multiplicatively 
with the number of nonlinear invocations, which increases with model depth
and sequence length, as well as the domain size of each LUT
(Appendix~\ref{appendix:lut_overhead}). Each evaluation consumes
fresh FSS material because the correlated randomness is single-use.
Since this randomness is input-independent, it can be generated
before an inference request and does not lie on the online critical
path. This separation shifts the bottleneck to offline 
provisioning rather than eliminating it entirely, as storage, 
communication, and replenishment requirements still scale with the 
number of evaluations. Consequently, our
design is suitable for scheduled or pre-provisioned
inference, while bursty, high-throughput serving remains
constrained by the absolute preprocessing cost.

Future efforts to reduce this absolute cost will require co-design at both the cryptographic 
and model levels. At the cryptographic level, batched DPF may reduce the
aggregate key size ~\cite{piske2024batcheddpf}. The cited construction reports a
$3$--$80\times$ reduction for large batches, but adapting its
HSS and public-key operations to our DPF/DCF
pipeline is left for future work. At the model level, reducing the number and 
domain size of nonlinear operations provides a complementary direction.
For example, 
sparse attention can reduce the number of attention scores processed 
by secure softmax, while further narrowing the input range
and using lower-precision LUT for each nonlinear function can reduce
cost. The resulting effect on
model accuracy requires further evaluation. 

\section{Conclusion}
We present a native three-party FSS construction that supports both
DPF and DCF with one GGM-tree traversal. As our core cryptographic contribution, 
this design leverages a $(t,u)$ role invariant, two relative correction words, 
and an exact $\mathsf{Post}$ reconstruction. At the system
level, its direct additive outputs integrate with RSS through lightweight
resharing and support the nonlinear protocols required by BERT,
GPT2, and Llama2. Extensive evaluations show that our framework reduces the
offline bottleneck of prior FSS-based systems while retaining
competitive online latency against state-of-the-art baselines.

While our semi-honest protocol provides a practical foundation for
STI, extending it to malicious security requires handling two distinct
corruptions. For a malicious online party, deviations can be caught by 
information-theoretic MACs to authenticate RSS computations \cite{Mosformer,Privformer}. 
However, a malicious dealer poses a harder challenge, as MACs cannot
guarantee that the FSS keys are well-formed. Closing this gap calls for
either zero-knowledge proofs \cite{weng2022antman,yang2021quicksilver}
to enforce verifiable key generation, 
or an authenticated-sharing paradigm for FSS. The recent Cavern
construction \cite{2+1malicious} explores the latter under an
honest-majority $(2+1)$ assumption, but remains confined to DPF.
Extending such authenticated sharing to our asymmetric DCF is left to
future work. Beyond
strengthening security guarantees, scaling these 
cryptographic protections poses another critical 
hurdle. Although our work significantly advances 
the efficiency of STI, running modern
LLMs under MPC remains computationally prohibitive. The overhead
is practical only in regulated domains where 
confidentiality requirements 
prohibit plaintext cloud inference or weight distribution.
Addressing these scalability 
and performance bottlenecks will be a vital direction 
for future work.

\section*{Acknowledgment}
We thank the anonymous reviewers for their valuable feedback. 
This work was supported by National Natural Science Foundation of China (Grant Nos. 62672502, 62472431, 62632012 and U25A20429), 
the Hunan Provincial Science Fund for Distinguished Young Scholars (Grant No. 2025JJ20066), 
the Science and Technology Innovation Program of Hunan Province (Grant No. 2026RC3120), 
and the National University of Defense Technology (Grant No. 26-ZZCX-JDZ-20).

\bibliographystyle{IEEEtran}
\bibliography{IEEEabrv,ref}

\appendices

\section{FSS-based Nonlinear Building Blocks}\label{appendix:Secure 3PC Protocols}

\subsection{GELU and SiLU}
To reduce overhead, we design a secure GELU protocol ($\Pi_{\text{GELU}}$, Algorithm \ref{alg:gelu}) optimized for CPU execution, inspired by SIGMA \cite{SIGMA}. Because the difference $\delta(x) = \text{ReLU}(x) - \text{GELU}(x)$ is symmetric and strictly zero outside $[-4, 4]$, we only precompute its values over $[0, 4]$. Discretizing the input domain to 6-bit precision bounds the lookup table (LUT) to exactly 256 entries: $\vec{T}_{\text{GELU}}[i] = \lfloor \delta(i/2^6) \cdot 2^f \rfloor$ for $i \in [0, 255]$. Swish-Gated Linear Unit (SiLU), the primary activation in Llama2, is instantiated using an identical LUT-oriented pipeline by SIGMA \cite{SIGMA}.

\begin{algorithm}[ht]
  \caption{GELU ($\Pi_{\text{GELU}}$)}
  \label{alg:gelu}
  \textbf{Input:} $(\setlength{\arraycolsep}{1pt} \renewcommand{\arraystretch}{0.5} \begin{array}{c} 3 \\ 2 \end{array})$-shared $\langle x \rangle$, and table $\vec{T}_{\text{GELU}}$. \\
  \textbf{Output:} $(\setlength{\arraycolsep}{1pt} \renewcommand{\arraystretch}{0.5} \begin{array}{c} 3 \\ 2 \end{array})$-shared $\langle z \rangle$ where $z = \text{GELU}(x)$.
  \begin{algorithmic}[1]
    \State $\langle y \rangle \leftarrow \mathcal{F}_{\text{trunc}}(\langle x \rangle, f-6)$ \Comment{$\mathcal{F}_{\text{trunc}}$ follows ABY3 \cite{mohassel2018aby3}}
    \State $\langle p_x \rangle \leftarrow \Pi_{\text{Select}}(\langle y \rangle, \langle x \rangle)$
    \State $\langle p_y \rangle \leftarrow \Pi_{\text{Select}}(\langle y \rangle, \langle y \rangle)$
    \State $\langle a \rangle \leftarrow 2 \cdot \langle p_y \rangle - \langle y \rangle, \quad \langle \delta \rangle \leftarrow 256 - \langle a \rangle$
    \State $\langle i \rangle \leftarrow \Pi_{\text{Select}}(\langle \delta \rangle, \langle a \rangle)$
    \State \textbf{return} $\langle z \rangle = \langle p_x \rangle - \Pi_{\text{LUT}}(\langle i \rangle, \vec{T}_{\text{GELU}})$
  \end{algorithmic}
\end{algorithm}

\subsection{Inverse and Reciprocal Square Root}
Following Mosformer \cite{Mosformer}, we compute division ($\Pi_{\text{Inv}}$, Algorithm \ref{alg:inverse}) via compressed intervals. A positive input $x$ is normalized into $[1/b, 1]$ by finding an exponent $k$ such that $b^k \leq x < b^{k+1}$. We apply $\Pi_{\text{DReLU}}$ against thresholds $b^i$ to identify $k$ securely as $k = \sum_i \vec{d}[i]$. The target $1/x$ is then computed using the retrieved scaling factor $b^{-(k+1)}$ and a compact LUT $\vec{T}_{\text{inv}}$ of size $(1 - 1/b)2^f$. 

Our reciprocal square-root protocol ($\Pi_{\text{Rsqrt}}$, Algorithm \ref{alg:rsqrt}) strictly reuses this interval-identification pipeline. It merely substitutes the table contents ($\vec{T}_{\text{exsqrt}}, \vec{T}_{\text{rsqrt}}$) and adjusts the final composition to output $1/\sqrt{x}$.

\begin{algorithm}[ht]
  \caption{Inverse ($\Pi_{\text{Inv}}$)}
  \label{alg:inverse}
  \textbf{Input:} $(\setlength{\arraycolsep}{1pt} \renewcommand{\arraystretch}{0.5} \begin{array}{c} 3 \\ 2 \end{array})$-shared $\langle x \rangle$, scaling base $b$, precision $f$, and tables $\vec{T}_{\text{exp}}$ (size $n = \lfloor \log_b 2^{2f} - 1 \rfloor$) and $\vec{T}_{\text{inv}}$. \\
  \textbf{Output:} $(\setlength{\arraycolsep}{1pt} \renewcommand{\arraystretch}{0.5} \begin{array}{c} 3 \\ 2 \end{array})$-shared $\langle z \rangle$ where $z = 1/x$.
  \begin{algorithmic}[1]
    \For{$i = 1$ to $n$ in parallel}
      \State $\langle d[i] \rangle \leftarrow \Pi_{\text{DReLU}}(\langle x \rangle - b^i)$
    \EndFor
    \State $\langle k \rangle \leftarrow \sum_{i=0}^{n-1} \langle d[i] \rangle$
    \State $\langle t \rangle \leftarrow \Pi_{\text{LUT}}(\langle k+1 \rangle, \vec{T}_{\text{exp}})$
    \State $\langle q \rangle \leftarrow \mathcal{F}_{\text{mul}}(\langle x \rangle, \langle t \rangle)$
    \State $\langle w \rangle \leftarrow \Pi_{\text{LUT}}(\langle q - 1/b \rangle, \vec{T}_{\text{inv}})$
    \State \textbf{return} $\langle z \rangle \leftarrow \mathcal{F}_{\text{mul}}(\langle t \rangle, \langle w \rangle)$
  \end{algorithmic}
\end{algorithm}

\begin{algorithm}[ht]
  \caption{Reciprocal Square Root ($\Pi_{\text{Rsqrt}}$)}
  \label{alg:rsqrt}
  \textbf{Input:} Identical to $\Pi_{\text{Inv}}$ but utilizes tables $\vec{T}_{\text{exsqrt}}$ and $\vec{T}_{\text{rsqrt}}$. \\
  \textbf{Output:} $(\setlength{\arraycolsep}{1pt} \renewcommand{\arraystretch}{0.5} \begin{array}{c} 3 \\ 2 \end{array})$-shared $\langle z \rangle$ where $z = 1/\sqrt{x}$.
  \begin{algorithmic}[1]
    \State \textit{Steps 1--3 are identical to Algorithm \ref{alg:inverse}.}
    \State $\langle t \rangle \leftarrow \Pi_{\text{LUT}}(\langle k+1 \rangle, \vec{T}_{\text{exp}}), \quad \langle s \rangle \leftarrow \Pi_{\text{LUT}}(\langle k+1 \rangle, \vec{T}_{\text{exsqrt}})$
    \State $\langle q \rangle \leftarrow \mathcal{F}_{\text{mul}}(\langle x \rangle, \langle t \rangle)$
    \State $\langle w \rangle \leftarrow \Pi_{\text{LUT}}(\langle q - 1/b \rangle, \vec{T}_{\text{rsqrt}})$
    \State \textbf{return} $\langle z \rangle \leftarrow \mathcal{F}_{\text{mul}}(\langle s \rangle, \langle w \rangle)$
  \end{algorithmic}
\end{algorithm}

\subsection{Softmax}
$\Pi_{\text{Softmax}}$ (Algorithm \ref{alg:softmax}) integrates secure Max ($\Pi_{\text{Max}}$), Exponentiation ($\Pi_{\text{exp}}$, adapted from BOLT \cite{Bolt}), and Division ($\Pi_{\text{Inv}}$). To compute $\Pi_{\text{Max}}$ over a $k$-element vector $ \langle \vec{x} \rangle$, we recursively divide the array into halves and apply $\Pi_{\text{Select}}$. This tree-based reduction effectively isolates the maximum value in exactly $\lfloor \log_2 k \rfloor$ steps.

\begin{algorithm}[ht]
  \caption{Softmax ($\Pi_{\text{Softmax}}$)}
  \label{alg:softmax}
  \textbf{Input:} $(\setlength{\arraycolsep}{1pt} \renewcommand{\arraystretch}{0.5} \begin{array}{c} 3 \\ 2 \end{array})$-shared vector $\langle \vec{x} \rangle$ of length $n$. \\
  \textbf{Output:} $(\setlength{\arraycolsep}{1pt} \renewcommand{\arraystretch}{0.5} \begin{array}{c} 3 \\ 2 \end{array})$-shared $\langle \vec{z} \rangle$ where $\vec{z} = \text{Softmax}(\vec{x})$.
  \begin{algorithmic}[1]
    \State Invoke $\Pi_{\text{Select}}$ recursively ($n-1$ times) to select $\langle x_{\text{max}} \rangle$.
    \For{$i = 0$ to $n-1$ in parallel}
      \State $\langle \delta[i] \rangle \leftarrow \langle \vec{x}[i] \rangle - \langle x_{\text{max}} \rangle$
      \State $\langle \tilde{e}[i] \rangle \leftarrow \Pi_{\text{Exp}}(\langle \delta[i] \rangle)$ 
    \EndFor
    \State $\langle s \rangle \leftarrow \sum_{i=0}^{n-1} \langle \tilde{e}[i] \rangle, \quad \langle r \rangle \leftarrow \Pi_{\text{Inv}}(\langle s \rangle)$
    \For{$i = 0$ to $n-1$ in parallel}
      \State $\langle \vec{z}[i] \rangle \leftarrow \mathcal{F}_{\text{mul}}(\langle \tilde{e}[i] \rangle, \langle r \rangle)$
    \EndFor
    \State \textbf{return} $\langle \vec{z} \rangle$
  \end{algorithmic}
\end{algorithm}

\subsection{LUT Domain Sizes and Memory Costs}
\label{appendix:lut_overhead}

Table~\ref{tab:lut_overhead_detailed} reports the domain sizes and memory costs for each LUT-based nonlinear protocol. 
Each LUT invocation requires two preprocessing components: (i) a 
compact DPF key distributed by the dealer, and (ii) a 
precomputed secret-shared vector $\vec{v}$ obtained by evaluating the key 
in the full domain. The DPF key size depends on the domain size of the output and tree 
depth. The vector storage is computed as the number of entries multiplied 
by the bitwidth of protocols: GELU and SwiGLU operate over $\mathbb{Z}_{2^{16}}$ (16-bit shares), while Inv, Rsqrt, and Softmax operate over $\mathbb{Z}_{2^{32}}$ (32-bit shares).

\begin{table}[h]
  \centering
  \footnotesize 
  \setlength{\tabcolsep}{3pt} 
  
  \caption{LUT Domain Sizes and Memory Costs per Invocation}
  \label{tab:lut_overhead_detailed}
  \begin{threeparttable}
    \begin{tabular}{@{}lccccc@{}}
      \toprule
      \textbf{Protocol} & \textbf{Domain} & \textbf{Entries} & \textbf{DPF Key} & \textbf{Vector} $\vec{v}$ & \textbf{Peak Mem.} \\
      \midrule
      GELU & 8 bits & 256  & 273 B & 512 B & 785 B \\
      SwiGLU & 10 bits & 1024  & 337 B & 2 KB & 2.33 KB \\
      Softmax (exp) & 4 bits & 16  & 146 B & 64 B & 210 B \\
      $\text{Inv (interval)}^\ast$ & 2 bits & 4  & 82 B & 16 B & 98 B \\
      $\text{Inv (lookup)}^\ast$ & 12 bits & 4096  & 402 B & 16 KB & 16.39 KB \\
      $\text{Rsqrt (interval)}^\ast$ & 3 bits & 8  & 164 B & 32 B & 196 B \\
      $\text{Rsqrt (lookup)}^\ast$ & 12 bits & 4096  & 402 B & 16 KB & 16.39 KB \\
      \bottomrule
    \end{tabular}
    \begin{tablenotes}[para,flushleft]
      \scriptsize
      \item Peak Mem. is dominated by the DPF key and the precomputed vector $\vec{v}$ that the protocol must materialize.
      \item $\ast$ indicate that Inverse and reciprocal square root use two-stage domain reduction with base $b=256$. The first stage selects which interval the input falls into. The second stage performs the lookup within the selected scaled interval.
    \end{tablenotes}
  \end{threeparttable}
\end{table}

\section{Correctness of $\mathsf{Post}(\cdot)$}
\label{appendix:Post}

Let $M=2^{\ell_{\mathrm{out}}}$ and $Q=2M$. For
$z\in\mathbb Z_Q$, let
$\bar z\in\{0,\ldots,Q-1\}$ be its canonical representative. Define
\[
\pi(z)=z\bmod M,\quad
\operatorname{Half}_M(z)
=
\left\lfloor\frac{\bar z}{2}\right\rfloor,
\quad
\operatorname{bit}(z)=\bar z\bmod2.
\]
The definition in Equation~\ref{eq:post-definition} maps
$\mathbb Z_Q$ to $\mathbb Z_M$.

\begin{lemma}[Modular halving]
\label{lem:post-machine}
For every $z,u\in\mathbb Z_Q$,
\[
2\operatorname{Half}_M(z)+\operatorname{bit}(z)
\equiv\pi(z)\pmod M
\]
and
\[
\operatorname{Half}_M(z+2u)
\equiv
\operatorname{Half}_M(z)+\pi(u)
\pmod M.
\]
\end{lemma}

\begin{proof}
Write $\bar z=2q+r$, where $r\in\{0,1\}$. Then
$\operatorname{Half}_M(z)=q$ and
$\operatorname{bit}(z)=r$, which proves the first identity.

For the second identity, reduction modulo $Q=2M$ changes
$\bar z+2\bar u$ by a multiple of $2M$. After halving, this changes
the result by a multiple of $M$, which vanishes in $\mathbb Z_M$.
\end{proof}

\begin{lemma}[Complementary rounding]
\label{lem:post-complement-exact}
For every $z\in\mathbb Z_Q$ and $\rho\in\{0,1\}$,
$\mathsf{Post}_0(z;\rho)+\mathsf{Post}_2(z;\rho)
\equiv\pi(z)\pmod M$.
\end{lemma}

\begin{proof}
By definition,
\[
\begin{aligned}
\mathsf{Post}_0(z;\rho)+\mathsf{Post}_2(z;\rho)
&=
2\operatorname{Half}_M(z)+\operatorname{bit}(z)\\
&\equiv\pi(z)\pmod M.
\end{aligned}
\]
The selector determines which evaluator accounts for the odd unit,
but does not change their sum.
\end{proof}

\begin{lemma}[Correction translation]
\label{lem:post-translation}
For $a,d,c\in\mathbb Z_Q$ and
$\rho=\operatorname{bit}(c)$,
\[
\begin{aligned}
&\mathsf{Post}_0(a+c;\rho)
+\mathsf{Post}_2(d+c;\rho)\\
&\qquad\equiv
\mathsf{Post}_0(a;0)
+\mathsf{Post}_2(d;0)
+\pi(c)
\pmod M.
\end{aligned}
\]
Moreover, if
$\operatorname{bit}(a)=\operatorname{bit}(d)$, then
\[
\mathsf{Post}_0(a;\rho)+\mathsf{Post}_2(d;\rho)
\equiv
\operatorname{Half}_M(a+d)
\pmod M.
\]
\end{lemma}

\begin{proof}
Write
\[
\bar a=2A+\alpha,\qquad
\bar d=2D+\delta,\qquad
\bar c=2C+\rho,
\]
where $\alpha,\delta,\rho\in\{0,1\}$. Reducing an addition modulo
$Q=2M$ changes its half by a multiple of $M$ and therefore does not
affect the result in $\mathbb Z_M$.

If $\rho=0$, adding $c$ increases both half terms by $C$. If
$\rho=1$, the parity changes contribute one additional unit across
the two outputs. In both cases, their sum increases by
$2C+\rho=\bar c$ modulo $M$, proving the first identity.

For the second identity, let
$\alpha=\delta=r$. The sum of the two outputs is
$A+D+r$, which is precisely
$\operatorname{Half}_M(a+d)$ modulo $M$.
\end{proof}

\textbf{Exact Reconstruction.}
On a non-target path, the DPF invariant gives
$z_0=z_1=z_2=z$. Lemma~\ref{lem:post-complement-exact} yields
\[
\mathsf{Post}_0(z;\rho)-\pi(z)+\mathsf{Post}_2(z;\rho)
\equiv0\pmod M.
\]

On the target path, consider the three possible terminal control
patterns. For $(t_0,t_1,t_2)=(1,1,0)$, the dealer sets
\[
c\equiv x_0+x_2-2x_1-2\beta\pmod Q.
\]
The values $x_0+c$ and $x_2$ have the same parity. Moreover,
\[
x_0+x_2+c
\equiv
2(x_1+c+\beta)
\pmod Q.
\]
The same-parity identity therefore gives
\[
\begin{aligned}
&\mathsf{Post}_0(x_0+c;\rho)
-\pi(x_1+c)+\mathsf{Post}_2(x_2;\rho)\\
&\qquad\equiv
\operatorname{Half}_M(x_0+x_2+c)-\pi(x_1+c)\\
&\qquad\equiv
\pi(x_1+c+\beta)-\pi(x_1+c)\\
&\qquad\equiv\beta\pmod M.
\end{aligned}
\]
The pattern $(0,1,1)$ is identical, with projected arguments
$x_0$ and $x_2+c$.

For $(t_0,t_1,t_2)=(1,0,1)$, define
$h_0=\mathsf{Post}_0(x_0;0),h_2=\mathsf{Post}_2(x_2;0)$,
and set
$c\equiv\beta+x_1-h_0-h_2\pmod Q$.
Lemma~\ref{lem:post-translation} gives
\[
\mathsf{Post}_0(x_0+c;\rho)
+\mathsf{Post}_2(x_2+c;\rho)
\equiv h_0+h_2+\pi(c)\pmod M.
\]
Consequently,
\[
\begin{aligned}
&\mathsf{Post}_0(x_0+c;\rho)-\pi(x_1)
+\mathsf{Post}_2(x_2+c;\rho)\\
&\qquad\equiv
h_0+h_2+\pi(c)-\pi(x_1)\\
&\qquad\equiv\beta\pmod M.
\end{aligned}
\]
Thus, all three terminal activation patterns reconstruct the payload
exactly in $\mathbb Z_M$.

As a concrete example, let $M=8$, $Q=16$,
$(t_0,t_1,t_2)=(1,1,0)$,
$x_0=x_1=x_2=0$, and $\beta=3$. The correction word is
\[
c=-6\bmod16=10,
\]
rather than $-6\bmod8=2$. Therefore,
\[
\mathsf{Post}_0(10;0)-\pi(10)+\mathsf{Post}_2(0;0)
=5-2+0
=3\pmod8.
\]

The same identities apply at each DCF level. On an off-path branch,
the three node values coincide and cancel by
Lemma~\ref{lem:post-complement-exact}. On the target path,
Lemma~\ref{lem:post-translation} realizes the scalar recurrence in
Algorithm~\ref{alg:ComputeVCW}. The correction word removes the
previous target-path residue and adds $\beta$ when the lose branch
is the left child. Hence $\mathsf{Post}$ introduces no precision
loss in DPF or DCF reconstruction.

\textbf{Distributional Role}
The arithmetic correctness of $\mathsf{Post}$ does not require its
output to be uniform. The security analysis uses only the closure of
computational indistinguishability under efficient deterministic
maps.

\begin{lemma}[Deterministic post-processing]
\label{lem:post-prg}
Let $(W,X)$ and $(W,U)$ be computationally indistinguishable
ensembles, and let $F$ be an efficient deterministic function. Then
\[
(W,F(W,X))\stackrel{c}{\approx}(W,F(W,U)).
\]
In particular,
\[
\mathsf{Post}(X)\stackrel{c}{\approx}\mathsf{Post}(U).
\]
\end{lemma}

\begin{proof}
A distinguisher for the post-processed ensembles could be composed
with $F$ to distinguish $(W,X)$ from $(W,U)$.
\end{proof}

For uniform $U\leftarrow\mathbb Z_M$, the distribution of
$\mathsf{Post}(U)$ need not be uniform over $\mathbb Z_M$. For
example, $\mathsf{Post}_2(U;0)$ has support of size at most $M/2$.
Accordingly, the hybrids in Appendix~\ref{appendix:security} retain
the exact distribution induced by applying $\mathsf{Post}$ to uniform
random sources. They never replace that distribution by an
independent uniform element of $\mathbb Z_M$.

\section{Theory Analysis}\label{appendix:Analysis}
We analyze the complexity of our nonlinear security protocols and provide correctness proofs for the three-party FSS framework.

\subsection{Correctness Analysis}\label{appendix:correctness}

\begin{theorem}
\label{thm:3pc-dpf-correctness}
For every target point $\alpha \in \{0,1\}^n$, payload $\beta \in \mathbb{Z}_{2^{\ell_{\mathrm{out}}}}$, and input $x \in \{0,1\}^n$, the outputs of Algorithm \ref{alg:DPF_Eval} satisfy
\[
\llbracket res \rrbracket_0 + \llbracket res \rrbracket_1 + \llbracket res \rrbracket_2 = f_{\alpha,\beta}(x).
\]
\end{theorem}

\begin{proof}
We proceed by induction on the tree depth. 
On the target path, the
parties occupy the ZeroIdx, OneIdx, and BothIdx roles.
Lines 10--28 of Algorithm~\ref{alg:DPF_Gen} preserve these roles on
the keep child and align all three states on the lose child.

If $x\neq\alpha$, let $d$ be the first differing level. From level
$d$ onward, the parties hold identical states. Their terminal
contributions therefore cancel by
Lemma~\ref{lem:post-complement-exact}.

If $x=\alpha$, the role invariant holds to the terminal level. The
three terminal activation patterns reconstruct $\beta$ by the case
analysis in Appendix~\ref{appendix:Post}. Hence the reconstructed
output is $0$ for $x\neq\alpha$ and $\beta$ for $x=\alpha$.
\end{proof}

\begin{theorem}
\label{thm:3pc-dcf-correctness}
Let each evaluator reuse the single-path traversal of Algorithm \ref{alg:DPF_Eval} and maintain a local running state $V_b^{(0)} = 0$. At level $i$, after selecting the branch determined by $x[i]$, evaluator $P_b$ updates
\[
\begin{aligned}
  V_b^{(i)} &\leftarrow V_b^{(i-1)} \\
  &\quad + \begin{cases}
  \mathsf{Post}\big(\mathrm{C}_{\mathbb{G}}(v_b^{\mathrm{path}_i}) + t_b^{(i-1)} V_{CW}^{(i)}\big), & b \in \{0,2\},\\
  -\big(\mathrm{C}_{\mathbb{G}}(v_1^{\mathrm{path}_i}) + t_1^{(i-1)} V_{CW}^{(i)}\big), & b = 1,
  \end{cases}
\end{aligned}
\]
where $\mathrm{path}_i \in \{L,R\}$ is the branch selected by $x[i]$. Then after the final level,
\[
V_0^{(n)} + V_1^{(n)} + V_2^{(n)} = f_{\alpha,\beta}(x),
\]
where $f_{\alpha,\beta}(x) = \beta$ iff $x < \alpha$, and $0$ otherwise.
\end{theorem}

\begin{proof}
DCF evaluation follows the DPF traversal and adds one scalar
contribution at each level. On the target path,
Algorithm~\ref{alg:ComputeVCW} uses $V_{CW}^{(i)}$ to cancel the
previous carried value $V_\alpha^{(i-1)}$. The exact translation
identity in Lemma~\ref{lem:post-translation} shows that the three
local updates reconstruct this recurrence without truncation.

Let $d$ be the first level at which $x$ differs from $\alpha$. If
$x[d]=1$ and $\alpha[d]=0$, the lose branch contains no payload. If
$x[d]=0$ and $\alpha[d]=1$, the correction adds $\beta$. After level
$d$, the three tree states coincide, and all later contributions
cancel by Lemma~\ref{lem:post-complement-exact}. The final result is
therefore $\beta$ exactly when $x<\alpha$.
\end{proof}

\subsection{Complexity Analysis.} \label{appendix:complexity}
Assuming an $\ell$-bit $(\setlength{\arraycolsep}{1pt} \renewcommand{\arraystretch}{0.5} \begin{array}{c} 3 \\ 2 \end{array})$-shared input $\langle x \rangle$ and output $\langle y \rangle$, we summarize the online communication complexity (rounds and bits) for our building blocks. \textbf{$\Pi_{\text{DReLU}}$} requires $\mathcal{F}_{\text{open}}$, $\mathcal{F}_{\text{reshare}}$, and $\mathcal{F}_{\text{B2A}}$ (3 rounds, $4\ell$ bits). \textbf{$\Pi_{\text{Select}}$} adds one $\mathcal{F}_{\text{mul}}$ (4 rounds, $5\ell$ bits). \textbf{$\Pi_{\text{LUT}}$} requires $\mathcal{F}_{\text{open}}$ and $\mathcal{F}_{\text{reshare}}$ (2 rounds, $2\ell$ bits). \textbf{$\Pi_{\text{Inv}}$} executes $n = \lceil \log_b (2^{2f} - 1) \rceil$ parallel $\Pi_{\text{DReLU}}$, 2 $\Pi_{\text{LUT}}$, and 2 $\mathcal{F}_{\text{mul}}$ (8 rounds, $(2n + 6)\ell$ bits). \textbf{$\Pi_{\text{Rsqrt}}$} adds one $\Pi_{\text{LUT}}$ to $\Pi_{\text{Inv}}$ (10 rounds, $(2n + 8)\ell$ bits). \textbf{$\Pi_{\text{GELU}}$} uses 3 $\Pi_{\text{Select}}$, 1 $\Pi_{\text{LUT}}$, and 1 $\mathcal{F}_{\text{trunc}}$ (5 rounds, $9\ell$ bits). Finally, \textbf{$\Pi_{\text{Softmax}}$} evaluates a $k$-element vector using parallel $\Pi_{\text{DReLU}}$ for $\Pi_{\text{Max}}$ and $\Pi_{\text{Exp}}$, followed by $\Pi_{\text{Inv}}$ and $\Pi_{\text{LUT}}$, totaling $2k+10$ rounds and $(2k+2n+8)\ell$ bits.

\subsection{Security Analysis}\label{appendix:security}
We compare the PRG-based implementation with an exact random-source
execution. This property captures whether replacing uniform random
sources with PRG-generated values introduces an efficiently detectable
difference. The random-source execution uses the same path logic,
correction formulas, and $\mathsf{Post}$ operations as the real
construction.

We stress the scope of this guarantee. Theorems~\ref{thm:3pc-dpf-security}
and~\ref{thm:3pc-dcf-security} establish \emph{pseudorandom realization}:
for a fixed function description $(\alpha,\beta)$, the key of each evaluator is
computationally indistinguishable from the same construction run with the
other parties' hidden values drawn from true random sources. 

\begin{definition}[Random-source realization]
\label{def:random-source-realization}
For $\mathsf F\in\{\mathsf{DPF},\mathsf{DCF}\}$, let
$\mathsf{Real}_{\mathsf F,b}
(1^\lambda;\alpha,\beta)$
denote the key-generation view of evaluator $P_b$ in the real
construction.

The experiment
$\mathsf{RandPost}_{\mathsf F,b}
(1^\lambda;\alpha,\beta)$
runs the same key-generation algorithm for the same
$(\alpha,\beta)$. Outputs of $G$ and
$\mathrm C_{\mathbb G}$ that are not generated from $P_b$'s local
seed are replaced by independent uniform values of the same domains.
All correction words and state transitions are then computed by the
original algorithms, including every invocation of
$\mathsf{Post}$.
\end{definition}

\begin{theorem}[DPF pseudorandom-realization security]
\label{thm:3pc-dpf-security}
Assume that $G$ is a secure PRG and that
$\mathrm C_{\mathbb G}$ is a secure pseudorandom mapping
\cite{Bolye1,Bolye2}. For every evaluator
$b\in\{0,1,2\}$ and every fixed $(\alpha,\beta)$,
\[
\mathsf{Real}_{\mathsf{DPF},b}
(1^\lambda;\alpha,\beta)
\stackrel{c}{\approx}
\mathsf{RandPost}_{\mathsf{DPF},b}
(1^\lambda;\alpha,\beta).
\]
\end{theorem}

\begin{proof}
Fix an evaluator $P_b$. Order the hidden invocations of $G$ and
$\mathrm C_{\mathbb G}$ according to their first use during key
generation. Replace these outputs one at a time by independent
uniform values of the same domains.

Adjacent hybrids differ in one PRG or pseudorandom-mapping output.
A distinguisher between two adjacent hybrids gives a distinguisher
against the corresponding primitive. After each replacement, the
roles, correction words, and subsequent states are computed exactly
as in the real construction. Since these are efficient deterministic
maps, computational indistinguishability is preserved.

At the terminal level, replacing the hidden mapped values by
$U_0,U_2\leftarrow\mathbb Z_M$ gives, for the branch
$t_1^{(n)}=1$,
\[
CW^{(n+1)}
=
U_0+U_2
-2\mathrm C_{\mathbb G}(s_1^{(n)})-2\beta,
\]
and, for the branch $t_1^{(n)}=0$,
\[
CW^{(n+1)}
=
\beta+\mathrm C_{\mathbb G}(s_1^{(n)})
-\mathsf{Post}_0(U_0;0)
-\mathsf{Post}_2(U_2;0).
\]
The second expression retains the exact distribution induced by
$\mathsf{Post}$. Its indistinguishability from the real expression
follows from Lemma~\ref{lem:post-prg}; no uniformity assumption is
needed.

If $q_G$ and $q_C$ are the numbers of replacements, the total
distinguishing advantage is at most
$q_G\operatorname{Adv}_{G}
+
q_C\operatorname{Adv}_{\mathrm C_{\mathbb G}}$,
which is negligible.
\end{proof}

\begin{theorem}[DCF pseudorandom-realization security]
\label{thm:3pc-dcf-security}
Under the assumptions of
Theorem~\ref{thm:3pc-dpf-security}, for every evaluator
$b\in\{0,1,2\}$ and every fixed $(\alpha,\beta)$,
\[
\mathsf{Real}_{\mathsf{DCF},b}
(1^\lambda;\alpha,\beta)
\stackrel{c}{\approx}
\mathsf{RandPost}_{\mathsf{DCF},b}
(1^\lambda;\alpha,\beta).
\]
\end{theorem}

\begin{proof}
The DCF key contains the DPF traversal state and the scalar
corrections $V_{CW}^{(1)},\ldots,V_{CW}^{(n)}$. The traversal state
is handled by Theorem~\ref{thm:3pc-dpf-security}.

When $t_1^{(i-1)}=1$, replacing the hidden mapped values by
$U_{0,i},U_{2,i}\leftarrow\mathbb Z_M$ gives
\[
\begin{aligned}
V_{CW}^{(i)}
={}&V_\alpha^{(i-1)}
+U_{0,i}+U_{2,i}
-2\mathrm C_{\mathbb G}(v_1^{\mathrm{Lose}})\\
&-2\beta\mathbf 1\{\mathrm{Lose}=L\}.
\end{aligned}
\]

When $t_1^{(i-1)}=0$, define
$\Delta_i=
-V_\alpha^{(i-1)}
+\mathrm C_{\mathbb G}(v_1^{\mathrm{Lose}})
+\beta\mathbf 1\{\mathrm{Lose}=L\}$
and
$R_i=
\mathsf{Post}_0(U_{0,i};0)
+\mathsf{Post}_2(U_{2,i};0)$.
The random-source correction is
$V_{CW}^{(i)}=\Delta_i-R_i$.
By Lemma~\ref{lem:post-prg}, the real correction is computationally
indistinguishable from this expression. The distribution of $R_i$ is
the distribution induced by the two real $\mathsf{Post}$ operations;
it is not replaced by a uniform element of $\mathbb Z_M$.

The update of $V_\alpha^{(i)}$ and all later levels are efficient
deterministic functions of the hybrid state. Applying the hybrid
argument at every level proves
\[
\mathsf{Real}_{\mathsf{DCF},b}
\stackrel{c}{\approx}
\mathsf{RandPost}_{\mathsf{DCF},b}.
\]
\end{proof}

\begin{theorem}[Conditional composition of the derived protocols]
\label{thm:derived-protocols-security}
In the hybrid model where the three-party DPF, DCF, and RSS
subprotocols realize their ideal functionalities against 
a single corrupted evaluator,
$\Pi_{\mathrm{DReLU}}$, $\Pi_{\mathrm{LUT}}$,
$\Pi_{\mathrm{Inv}}$, $\Pi_{\mathrm{Rsqrt}}$, and
$\Pi_{\mathrm{GELU}}$ securely realize their respective
functionalities in the semi-honest model.
\end{theorem}

\begin{proof}
Under the stated hybrid-model assumptions, the claim follows from
the standard sequential composition of semi-honest protocols. For any single corrupted evaluator, each
opened value is masked by fresh input-independent randomness unknown
to that evaluator. The remaining steps are local computations or
calls to the secure subprotocols. This view can therefore be
simulated from the prescribed leakage.
\end{proof}

\section{Model Configurations in Our Experiments}\label{appendix:model}
The parameters of BERT-base, GPT2-base and Llama2-7B are defined by three hyperparameters: the number of layers $B$, the hidden dimension $D$, and the number of attention heads $H$, as detailed in Table \ref{tab:model_configs}.

\begin{table}[h]
\caption{Model configurations used in the experiments}
\label{tab:model_configs}
\centering
\begin{tabular}{lcccc}
\toprule
Model & Parameters & $B$ & $D$ & $H$ \\
\midrule
BERT-base & 110M & 12 & 768 & 12 \\
GPT2-base & 124M & 12 & 768 & 12 \\
Llama2-7B & 7B   & 32 & 4096 & 32 \\
\bottomrule
\end{tabular}
\end{table}



%

\end{document}